\documentclass[longauth]{aa}
\usepackage{longtable}
\usepackage{caption}
\usepackage{subcaption}
\usepackage{graphicx}
\usepackage{txfonts}
\usepackage[fleqn]{amsmath}	
\usepackage{amssymb}	
\usepackage{mathtools}
\usepackage{hyperref}
\usepackage[dvipsnames]{xcolor}

\hypersetup{
  colorlinks=true,   
  citecolor=MidnightBlue,    
  urlcolor=MidnightBlue,     
  linkcolor=MidnightBlue,     
}

\bibpunct{(}{)}{;}{a}{}{,} 
\usepackage{lscape}

\newcommand{\lxluv}{$L_{\rm X}-L_{\rm UV}$\xspace}

\newcommand{\oiii}{[\ion{O}{iii}]\xspace}

\newcommand{\kms}{$\rm km \, s^{-1}$\xspace}
\newcommand{\ergs}{$\rm erg \, s^{-1}$\xspace}
\newcommand{\Hb}{H$\beta$\xspace}
\newcommand{\Ha}{H$\alpha$\xspace}
\newcommand{\Mgii}{\ion{Mg}{ii}\xspace}
\newcommand{\Lopt}{$L_{5100 \, \AA}$\xspace}
\newcommand{\FWHM}{$\rm FWHM_{\rm H\beta}$\xspace}

\newcommand{\Feii}{\ion{Fe}{ii}\xspace}

\newcommand{\Mbh}{$M_{\rm BH}$\xspace}

\newcommand{\CHIdof}{$\chi^2_{dof}$\xspace}
\newcommand{\Lbol}{$L_{\rm bol}$\xspace}
\newcommand{\ER}{$\lambda_{\rm Edd}$\xspace}
\newcommand{\FWSIG}{$\rm FWHM/\sigma$\xspace}

\DeclareRobustCommand{\ion}[2]{%
\relax\ifmmode
\ifx\testbx\f@series
{\mathbf{#1\,\mathsc{#2}}}\else
{\mathrm{#1\,\mathsc{#2}}}\fi
\else\textup{#1\,{\mdseries\textsc{#2}}}%
\fi}

\newcommand{\jwst}{\textit{JWST}\xspace}

\begin{document}

   \title{The shape of broad Balmer lines in quasars: accretion, inclination, and everything in between}

  \author{Bartolomeo Trefoloni\inst{1,2}  \thanks{\email{bartolomeo.trefoloni@sns.it}},
  Stefano~Carniani\inst{1},
  Roberto~Maiolino\inst{3,4,5},
  Francesco~D'Eugenio\inst{3,4},
  Xihan~Ji\inst{3,4,6},
  Alessandro~Marconi\inst{2,7},
  Cosimo~Marconcini\inst{8},
  Giovanni~Mazzolari\inst{9,10},
  Eleonora~Parlanti\inst{1,10},
  Guido~Risaliti\inst{2,7},
  Andrea~Sacchi\inst{11,12},
  Jan~Scholtz\inst{3,4},
  Matilde~Signorini\inst{2,13},
  Sandra~Zamora\inst{1}}

\institute{
Scuola Normale Superiore, Piazza dei Cavalieri 7, I-56126 Pisa, Italy\\
\email{bartolomeo.trefoloni@sns.it}
\and INAF -- Osservatorio Astrofisico di Arcetri, Largo Enrico Fermi 5, I-50125 Firenze, Italy
\and Kavli Institute for Cosmology, University of Cambridge, Madingley Road, Cambridge CB3 0HA, UK
\and Cavendish Laboratory -- Astrophysics Group, University of Cambridge, 19 JJ Thomson Avenue, Cambridge CB3 0HE, UK
\and Department of Physics and Astronomy, University College London, Gower Street, London WC1E 6BT, UK
\and Institute for Astronomy, School of Physics, Zhejiang University, 310058 Hangzhou, China
\and Dipartimento di Fisica e Astronomia, Universit\`a degli Studi di Firenze, via G. Sansone 1, 50019 Sesto Fiorentino, Firenze, Italy
\and Centro de Astrobiolog\'ia (CAB), CSIC-INTA, Camino Bajo del Castillo s/n, 28692 Villanueva de la Ca\~nada, Spain
\and Max-Planck-Institut f\"ur extraterrestrische Physik, Gie\ss enbachstra\ss e 1, 85748 Garching, Germany
\and Dipartimento di Fisica e Astronomia ``Augusto Righi'', Universit\`a di Bologna, Via Gobetti 93/2, I-40129 Bologna, Italy
\and INAF -- Istituto di Astrofisica Spaziale e Fisica Cosmica di Milano, via A. Corti 12, I-20133 Milano, Italy
\and Center for Astrophysics $\vert$ Harvard \& Smithsonian, 60 Garden Street, Cambridge, MA 02138, USA
\and European Space Agency (ESA), European Space Research and Technology Centre (ESTEC), Keplerlaan 1, 2201 AZ Noordwijk, the Netherlands
}

\titlerunning{The shape of broad Balmer lines in quasars}
\authorrunning{B. Trefoloni et al.}

\abstract{The shape of broad emission lines encodes the kinematics of the broad line region (BLR), yet single-epoch profiles are routinely reduced to simple analytical forms whose physical meaning is rarely tested. We present a systematic study of broad H$\alpha$ and H$\beta$ profiles in $\sim$1000 high signal-to-noise (S/N) quasars from the Sloan Digital Sky Survey Data Release 16 quasar catalog (SDSS-DR16Q) at $z<0.35$, which we fit with Gaussian, Lorentzian, Voigt, double-Gaussian, and Gaussian$\ast$Exponential profiles. Regardless of the details of the fitting routine, Gaussian and Lorentzian profiles are preferred respectively at the high and low ends of the FWHM distribution, while the other profiles cluster at intermediate widths, with little dependence on luminosity. 
A more robust, model-independent descriptor is the ratio of FWHM to line dispersion, FWHM/$\sigma$. Narrower lines have lower FWHM/$\sigma$, suggesting that isotropic motions carry more weight relative to rotation. Although this trend could align with decreasing black hole masses, and hence higher Eddington ratios at fixed luminosity, a simple projection argument shows that a change in inclination alone can reproduce a similar trend. Quasars with high [\ion{O}{iii}] equivalent widths, preferentially observed at higher inclinations, show higher \FWSIG than a matched control sample (at $\sim4\,\sigma$): this supports the inclination interpretation, but an Eddington-ratio origin of this trend cannot be excluded. Finally, the exponential profile, recently invoked as a signature of electron scattering in the \textit{JWST}-discovered ``little red dots'' (LRDs), is statistically preferred in $\sim$20\% of our quasars, although the exact fraction depends on the details of the spectral decomposition. However, sources where an exponential profile is statistically preferred across all our fitting runs show blue continua, weak Balmer breaks, no Balmer absorption, and normal X-ray emission. Altogether, these results caution against over-interpreting the physical meaning of simple analytical line profiles.}


   \maketitle
%

\section{Introduction}
Accretion onto supermassive black holes (SMBHs, with masses $M_{\rm BH}\gtrsim 10^{6} \, M_{\rm \odot}$) powers nuclear activity on pc and sub-pc scales, emitting enormous amounts of light. Besides their exceptional brightness, active galactic nuclei (AGN), of which quasars (QSOs) are the brightest subsample, stand out from inactive galaxies through a steeply rising UV continuum (\citealt{vanden2001composite}), variability (e.g. \citealt{ulrich1997variability}), and X-ray emission (e.g. \citealt{szokoly2004chandra}). In addition to these typical features, broad permitted lines (with full width at half maximum, FWHM, $\gtrsim$1000 \kms) remain the optical and UV spectroscopic benchmark.

Broad lines arise in the broad line region (BLR), a dense ($n_e \sim 10^{8-13} \, \rm cm^{-3}$), dust-free region extending below the pc scale (e.g. \citealt{chen2023broad} and references therein), located outside the hot core of the accretion disc and within the dust-sublimation radius, which sets the inner face of the dusty torus (\citealt{netzer1993dust}). The BLR is spatially unresolved in direct imaging, with the rare exceptions of gravitationally lensed sources (\citealt{sluse2012microlensing, guerras2013microlensing}) and near-infrared interferometry (e.g. \citealt{gravity2018spatially}), so our understanding of its physics relies predominantly on the spectroscopic analysis of broad lines and their variability (e.g. \citealt{sulentic2000phenomenology}). Over the last 35 years, multi-wavelength reverberation mapping (RM) campaigns have begun to characterise this region (e.g. \citealt{cackett2021reverberation} and references therein), confirming its compactness and revealing both an ionisation and a density stratification (see e.g. \citealt{mcdougall2025ozdes} and references therein). A key RM result is the radius--luminosity ($R-L$) relation, $R_{\rm BLR} \sim L_{\lambda}^{0.3-0.5}$, where $L_{\lambda}$ is the monochromatic continuum luminosity at some optical or UV wavelength (\citealt{kaspi2000reverberation}), implying that the luminosity can thus be used as a proxy for the BLR radius. Combined with the width (either the FWHM or the second moment, $\sigma$) of a broad line assumed to be virialised and a virial factor ($f$) accounting for the poorly constrained BLR geometry, this yields single-epoch (SE) \Mbh estimates (e.g. \citealt{vestergaard2006determining}).

Yet, the geometry and kinematics of the line-emitting gas (which embed the dependence on \Mbh) are intrinsically complex and poorly understood, and this substantially contributes to the large systematic uncertainties on SE \Mbh ($\sim0.4$ dex; \citealt{shen2013mass}). RM campaigns showed that the response functions of optical recombination lines do not peak at zero delay, contrary to the expectation for a spherically symmetric gas distribution (\citealt{horne1991echo, ferland1992anisotropic}). This motivated parametric models assuming specific geometries, such as rings, discs, or cones of photoionised clouds (e.g. \citealt{pancoast2011geometric}), to infer the BLR transfer function and dynamically reproduce the observed line profiles. However, owing to the interplay between the kinematics, spatial distribution, and physical conditions of the clouds, the incident radiation field, and the viewing angle, fairly different configurations can produce remarkably similar line shapes (e.g. \citealt{goad2012broad}).

Understanding what drives broad-line shapes has become even more pressing with the recent discoveries of the \textit{James Webb Space Telecope} (\jwst; \citealt{gardner2023james}). In its first six years of operations, \jwst has revealed a widespread population of faint, previously undetected sources showing broad emission lines at $z\gtrsim4$ which, unexpectedly, differ significantly from both luminous high-redshift QSOs and local luminosity-matched broad-line AGN. These sources frequently lack high-ionisation nebular lines (\citealt{ubler2023ga, maiolino2024jades, zucchi2025black}) and the optical \ion{Fe}{ii} bump (\citealt{trefoloni2025missing}), show weak or absent broad-band photometric variability (\citealt{kokubo2025challenging}, but see also \citealt{ji2026lord} for a local counterexample, and \citealt{Lin2026variability} for claims of relatively normal variability), and are X-ray and radio weak (\citealt{maiolino2025jwst, sacchi2025chandra,Comastri2026,Geris2026b,mazzolari2026radio}, but see \citealt{hviding2026x} for a notable X-ray detected source). The `little red dots' (LRDs; \citealt{matthee2024little}, but see also the blue dots; LBDs \citealt{brazzini2026little,Geris2026b}) sub-population is further characterised by a compact morphology, a ``V-shaped'' spectral energy distribution (SED) with inflection close to the Balmer limit, and frequent absorption features in the broad Balmer lines. Lacking the other typical AGN hallmarks, these sources owe their AGN classification solely to broad permitted lines with FWHM larger than $\rm \sim 800 \, km \, s^{-1}$. Proposed explanations for the puzzling appearance of these sources range from super-Eddington accretion (\citealt{madau2026little}) to dense-gas cocoons enshrouding rapidly accreting black holes (\citealt{begelman2026little}). In these scenarios, X-ray weakness could be both due to an extremely soft X-ray spectrum promoted by a funnel-like super-Eddington disc structure (e.g. \citealt{madau2024x}), absorption from the large column density embedding the accreting SMBH (e.g. \citealt{maiolino2025jwst,
sneppen2026}), or a combination of the two. Extremely dense gas ($\gtrsim 10^9 \, \rm cm^{-3}$) in the BLR or its immediate surroundings would also cause the often observed Balmer absorption features and the Balmer break (\citealt{Juodzbalis2024,inayoshi2025extremely}). Although each scenario explains only a subset of the observations, all imply a non-standard BLR, and several authors have sought clues on its physical conditions from broad-line profiles. The dense-gas cocoon scenario offers a physical picture to interpret the exponential profiles, often adopted to reproduce the broad Balmer lines of LRDs, in terms of scattering by a large column of free electrons (e.g. \citealt{rusakov2026little, sneppen2026inside}). In this framework, an intrinsically narrow core (FWHM$\lesssim$1000 \kms) is broadened as a result of the electron scattering, hence also implying SMBH masses overestimated by up to two orders of magnitude. However, \citet{brazzini2026little} and \citet{scholtz2026little} (S26) showed that the broad Balmer lines observed in LRDs are equally well described by exponential or Lorentzian profiles: there, the authors argue that a kinematically stratified BLR can produce such profiles \citep[see also the more detailed modelling in ][]{madau2026wings}, thus questioning the interpretation of the exponential wings as a direct proof of electron scattering in a gas cocoon.

Interpreting the BLR structure and kinematics, and how it reflects the central SMBH properties in these high-redshift sources, requires a robust low-redshift empirical baseline. While recent high-redshift studies have mostly focused on single objects or small samples, key information on the BLR and its spectroscopic appearance can be gained by investigating the drivers of line profiles across a large, well-characterised population of AGN. In this work, we study broad emission-line shapes in a large sample of high signal-to-noise (S/N), local ($z\lesssim0.35$) optically selected broad line quasars from the Sloan Digital Sky Survey (SDSS; \citealt{york2000sloan}), the population where these features have been most amply detailed. By systematically parametrising the broad-line profiles of the SDSS sample, and linking them to fundamental accretion properties, we aim to establish a comparative framework for interpreting the shape of broad lines in the overall quasar population as well as for the non-Gaussian broad-line profiles of the emerging \jwst populations. The paper is structured as follows: Sections~\ref{sec:data} and \ref{sec:methods} present the dataset and methods, Section~\ref{sec:results} describes the results. We perform a direct comparison with the optical properties of \jwst-discovered broad line AGN in Section~\ref{sec:exp_profile}. We discuss our results in Section~\ref{sec:discussion}, while Section~\ref{sec:conclusions} summarises our conclusions. We adopt a flat $\Lambda$CDM cosmology with $\rm H_0 = 70 \, km \, s^{-1} \, Mpc^{-1}$, $\Omega_{\Lambda} = 0.7$, and $\Omega_{m}=0.3$.

\section{Data}
\label{sec:data}

We aim to investigate which analytical models are best suited to the broad \Ha and \Hb lines in the population of optically-selected quasars, and whether these models evolve with the accretion parameters most likely to govern the BLR physics, such as the black hole mass (\Mbh), the bolometric luminosity (\Lbol) or the Eddington ratio (\ER). Here, we describe how we tuned our selection to optimise the sample for these goals.

\subsection{Assembling the sample}
\label{sec:sample}

\begin{figure}[h!]
\centering
\includegraphics[width=0.9\linewidth,clip]{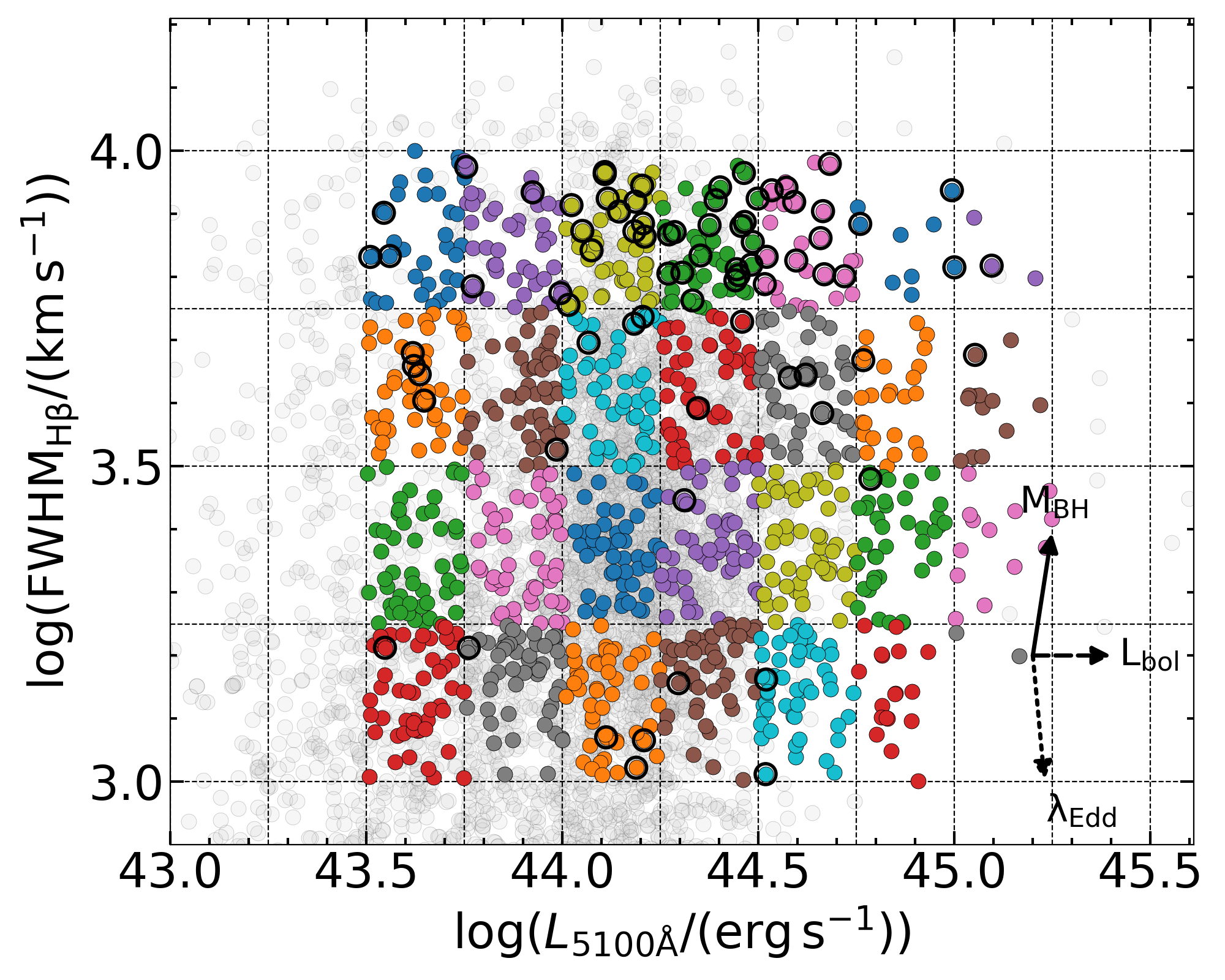}
\caption{The parent and the main samples (grey and coloured points, respectively) in the \Lopt--\FWHM parameter space. Thick-edged circles mark sources with double-peaked Balmer lines. The arrows in the bottom right corner mark the directions of increasing \Mbh, \Lbol and \ER. Random colours are used to enhance the binning visibility.}
\label{fig:parspace}
\end{figure}

The sample is drawn from the sixteenth data release of the SDSS quasar catalogue (SDSS DR16; \citealt{lyke2020sloan}). Our aim is twofold: on the one hand, we intend to systematically compare different simple analytical line profiles, for which the highest available signal-to-noise (S/N) is a key requirement. On the other hand, we wish to explore how the shape of Balmer lines depends on typical accretion parameters, which requires the sample to cover a parameter space where these quantities can be represented. The plane formed by the 5100 \AA\, monochromatic luminosity (\Lopt) and the \Hb FWHM (\FWHM) is an ideal choice for these goals. Being made of observed quantities, each data point is only affected by the statistical uncertainties of the spectral fit. Moreover, different prescriptions for \Mbh (e.g. different SE calibrations) or \Lbol can be adopted without reshaping the parameter space, as the directions of increasing \Mbh, \Lbol or \ER, can be easily projected onto it (see Fig.~\ref{fig:parspace})\footnote{More elaborate combinations of these accretion parameters might actually be responsible for the evolution of the broad line profiles in this parameter space. For the sake of an economic approach, however, we limit our analysis to those mentioned here.}. In addition, \Lopt and \FWHM have nearly null covariance in the fit of individual sources, so the uncertainties on each point are essentially uncorrelated. Conversely, a parameter space of derived quantities, for instance \Mbh--\Lbol, would introduce systematic uncertainties on each point and an undesired correlation between the axes.

We draw our sample from the catalogue of spectral properties of \citet[WS22]{wu2022catalog}, who performed a comprehensive spectroscopic analysis of the SDSS DR16Q spectra, and used the catalogue values to place the sources in the \Lopt--\FWHM parameter space\footnote{The catalogue values of \Lopt and \FWHM are used only at this selection stage. For the remainder of the paper we employ the results of our own spectral fits using the `multi-Gaussian' approach described in Section~\ref{sec:methods}. Detailed tests on both the continuum and line parameters confirmed a good agreement between our spectral analysis and the catalogue values.}. We first imposed a redshift cut at $z<0.35$, which ensures that both \Ha (and a redwards continuum window) and \Hb are well covered by the SDSS spectrograph. Adding basic quality cuts on these lines, as suggested by the catalogue authors, defines a parent sample of 6541 sources.

At this stage, to avoid sources with extremely narrow \Hb profiles, where disentangling the broad, narrow, and possible outflow components can be particularly challenging, we used the catalogue FWHM of the full \Hb profile (i.e. narrow plus broad, rather than broad only), as this sets a lower limit to the FWHM of the broad component. The mean difference between the FWHM of the broad and the total profile is $\sim$ 2000 \kms for our sample. This choice also avoids the artificial edge in the FWHM distribution at 1200 \kms due to the lower bound set by the catalogue authors. Our `multi-Gaussian' fits match the fluxes and widths of the broad profiles reported in the catalogue extremely well. As for spectral quality, a bare S/N cut would bias the sample towards the brightest sources. To avoid this, we first binned the parameter space with a 0.25 dex wide tessellation between $\rm \log (L_{5100 \AA}/(erg \, s^{-1}))=[43.50,45.25]$ and $\rm \log (FWHM_{H\beta}/(km \, s^{-1}))=[3.00,4.00]$. The lower luminosity bound ensures that the continuum is not dominated by stellar continuum from the host galaxy, while the upper one is set by the scarcity of luminous sources at this redshift. Along the \FWHM axis, the 1000 \kms bound is the classic demarcation for broad line AGN, whereas the 10,000 \kms limit is again due to the low number of sources exceeding this value. In each bin, we then required basic quality cuts on both \Ha and \Hb (see Section 4 in WS22) and sorted the spectra by the median S/N per spectral channel across the whole spectrum. We picked the top 50 objects in each bin, or all of them if the bin contained fewer than 50 sources, which is the case for 9 of the 28 bins. This yields a total of 1095 objects in 28 bins, a good compromise between a representative sample and a manageable total size.

We then visually inspected all the pre-selected spectra and excluded i) noisy spectra with faint broad \Hb (median S/N$\simeq 5$ and EW$\simeq$20~\AA)\footnote{These objects could still be studied through the \Ha profile, and could be extremely interesting to investigate the effect of reddening, which is likely responsible for their faint \Hb. Nonetheless, since we leverage the simultaneous fit of \Ha and \Hb kinematics to robustly constrain the broad line profile, we preferred to discard them.}; ii) clearly faulty spectra (e.g. with large spectral gaps or lines not fully covered), extremely noisy spectra, or spectra with erroneous redshifts; and iii) objects with strongly asymmetric or peculiar (e.g. outflow-dominated or double-peaked) line profiles. Regarding this latter point, we recall that we aim to explore how well simple (symmetric) analytical profiles reproduce the observed shape of broad Balmer lines. While these are nothing but a crude mathematical approximation of the actual BLR emission, they provide decent fits at the typical data quality of optical spectroscopic surveys. Deeper, higher-resolution observations reveal the shortcomings of this approach, as high-quality datasets show bumpy, irregular line profiles (see e.g. \citealt{marasco2020galaxy}). Furthermore, we intend to draw implications for faint high-$z$ \jwst sources, for which all the analytical profiles adopted in the literature to reproduce broad lines are symmetric. As these models would inevitably fail to reproduce strongly asymmetric profiles (e.g. disc-like profiles, \citealt{eracleous2003completion}; or outflow-dominated profiles, e.g. WISE 2246–0526, \citealt{vayner2025powerful}), we excluded such objects from the main sample. Nonetheless, we flagged the objects with double-peaked or concurrently asymmetric \Ha and \Hb profiles (78 QSOs in total), likely associated with disc-shaped BLRs (e.g. \citealt{storchi2017double}), and analysed them with the `multi-Gaussian' approach (see Section~\ref{sec:spectral_fits}).

Out of the 1095 sources selected at the binning stage, we excluded 32 because of faulty or noisy spectra (points i and ii) and flagged 78 as double-peaked. We tested the different line profiles on the remaining 985 sources, while performing the `multi-Gaussian' fit on the 1063 sources including the double-peaked ones. This latter sample, which forms the core of our analysis, is shown in Fig.~\ref{fig:parspace}. There, we also highlight the directions of increasing \Mbh and \Lbol (using respectively the \citealt{vestergaard2006determining} and the \citealt{netzer2019bolometric} calibrations) and, consequently, \ER.

\section{Methods}
\label{sec:methods}

\subsection{Spectral fits}
\label{sec:spectral_fits}

Before fitting, we corrected each spectrum for Galactic extinction using the dust map of \citet{schlegel1998maps} (as updated in \citealt{schlafly2011measuring}) and the \citet{fitzpatrick1999correcting} extinction curve with $R_V$=3.1, and shifted it to the rest frame using the catalogue redshift. We explored multiple approaches, denoted as `RUNS', which differ in both the model components and the fitting routine (see Table~\ref{tbl:runs}). To assess how the choice of the continuum influences the best-fit line model, we employed four different continua. In the first three runs, we adopted a broken power law with different pivot wavelengths: two segments joined at 5500\,\AA\ in RUN1; three segments with breaks at 5100\,\AA\ and 6200\,\AA\ in RUN2; and four segments with breaks at 5100\,\AA, 5500\,\AA, and 6200\,\AA\ in RUN3. Physically, the different power-law slopes reflect the combined contributions of the accretion disc, the stellar continuum, and possible dust reddening. In RUN4, following \citet{wu2022catalog}, we modelled the continuum as a power law plus a third-degree Chebyshev polynomial. We verified that none of the spectra exhibited stellar features strong enough to require a starlight component.

Broad lines were reproduced with five analytical profiles, encompassing a wide range of physical mechanisms potentially responsible for line broadening:
\begin{enumerate}
    \item Gaussian -- typically associated with Doppler motions in the gravitational potential of a central BH (e.g. \citealt{peterson1999keplerian, fromerth2000determination}).
    
    \item Lorentzian -- the Lorentzian shape of low-ionisation lines (\Mgii, \Hb) has mostly been attributed to turbulent motions in the outer accretion disc (\citealt{goad2012broad}), as predicted by models where the BLR originates from dusty material launched by the disc radiation pressure (e.g. the FRADO model; see \citealt{naddaf2022radiation} and references therein). Alternatively, this profile might arise from shock breakouts in dense winds (\citealt{moriya2012diversity}).
    
    \item Voigt -- the convolution of a Gaussian and a Lorentzian profile, which arises when a Gaussian (Doppler) core is combined with the extended Lorentzian wings described above (see e.g. \citealt{jones2024ga} and references therein).

    \item Double Gaussian -- can be justified by different physical pictures. A two-phase BLR (e.g. \citealt{nagoshi2024probing, wu2025composite, rosborough2025modeling}) can be simplistically modelled with two Gaussians. Moreover, even within a single-phase BLR, each line is expected to arise from a locally optimally emitting shell (\citealt{baldwin1995loc}) with its own kinematical structure (e.g. \citealt{grier2017structure}; see \citealt{madau2026wings} for an application to \jwst-selected objects). In this framework, a double Gaussian is an extreme simplification of a more complex kinematical stratification.

    \item Gaussian $\ast$ Exponential -- exponential wings may arise from a large column density of free electrons, as argued for the \Ha profile of NGC4395 (\citealt{laor2006evidence}). This model has recently been invoked to explain the exponential broad \Ha wings of LRDs as the result of electron scattering within a dense cocoon (\citealt{rusakov2026little, chang2026impact}). We adopted the analytical form of \citet[their Eq. 2]{brazzini2025ruling}.
\end{enumerate}

We fit all models between between rest-frame 4400\,\AA--7000\,\AA. In order to reduce degeneracies through physically motivated assumptions, we tied the velocity offsets of \Ha and \Hb, as comparable velocity shifts are expected for the two lines, while leaving their fluxes and widths free. The broad-line FWHM was allowed to range between 800 \kms and 16000 \kms, encompassing the full range observed in the SDSS catalogue, and the broad Balmer lines were allowed to shift by $\pm$1000 \kms from the expected rest-frame position. Assuming that the broad lines peak at the systemic redshift, the observed distribution of redshift uncertainties implies a negligible fraction of sources with larger offsets (see also Figure 8 in WS22).

In addition to the broad lines, we included two sets of components, representing the `core' narrow line region (NLR) and a possible outflow. In particular, we included narrow components for \Ha, \Hb, the [\ion{O}{iii}]$\lambda\lambda4959,5007$ doublet, the [\ion{N}{ii}]$\lambda\lambda6548, 6584$ doublet, and the [\ion{S}{ii}]$\lambda\lambda6718,6733$ doublet. To minimise degeneracies, we tied the kinematics within each set of NLR lines, and fixed the [\ion{O}{iii}]$\lambda5007$/[\ion{O}{iii}]$\lambda4959$ and [\ion{N}{ii}]$\lambda6585$/[\ion{N}{ii}]$\lambda6550$ flux ratios to three (\citealt{osterbrock1989astrophysics}). To improve the residuals, we also added kinematically free broad and narrow Gaussians for the fainter permitted transitions \ion{He}{ii}$\lambda4687$, \ion{He}{i}$\lambda5875$, and a narrow component for the forbidden ones [\ion{Fe}{vii}]$\lambda6087$, [\ion{O}{i}]$\lambda6302$ and [\ion{O}{i}]$\lambda6366$. Since outflow components are generally broader than the core components and shifted with respect to the NLR redshift, they can alter the appearance of the broad line profile (e.g. \citealt{carniani2015ionised}). Besides tying the kinematics of all the NLR components, we explored increasingly larger upper boundaries for the velocity dispersion of the NLR outflow component ($\rm \sigma_{NLR,out}$): $\rm 1000 \, km \, s^{-1}$, $\rm 1250 \, km \, s^{-1}$, and $\rm 1500 \, km \, s^{-1}$ for RUN1, RUN2, and RUN3, respectively, and the intermediate value of $\rm 1250 \, km \, s^{-1}$ for RUN4. These values are in the range of the most powerful ionised outflows observed in extremely red quasars (e.g. \citealt{perrotta2019erqs}), and therefore constitute a reasonable upper limit for our comparatively fainter sources. Lastly, we reproduced the optical \Feii pseudo-continuum with the \citet{boroson1992emission} template. 

For RUN1, RUN2, and RUN3, we used a custom code based on the \textsc{IDL MPFIT} package (\citealt{markwardt2009mpfit}), which solves the least-squares problem with the Levenberg–Marquardt technique (LM; \citealt{more_1978}). RUN4 was carried out with another custom code based on the python package \textsc{lmfit}\footnote{\url{https://lmfit.github.io/lmfit-py/intro.html}}, for which extensive tests led us to prefer, for robustness and consistency, the `leastsq' method, again an implementation of the LM technique. The modelling and fitting frameworks, including the boundaries adopted for the BLR and NLR kinematics, are summarised in Tables~\ref{tbl:BLR_bounds} and \ref{tbl:runs}. We also ran an additional set of `non-parametric' fits, in which the broad Balmer lines were reproduced as the sum of three broad Gaussians, using the continuum and minimisation scheme of RUN2. We refer to this as the `multi-Gaussian' profile, and applied it to the full sample of 1063 objects, including the double-peaked sources. For this approach, parameter uncertainties were estimated as half the 16--84th interpercentile range of the best-fit values from 20 mock spectra, generated by randomising each spectral channel’s flux according to its per-pixel uncertainty. We stress that the sole aim of this supplementary framework is to reproduce the global shape of \Ha and \Hb as closely as possible with minimal assumptions on their analytical form. Its flexibility allows this approach to capture asymmetries and bumps missed by the simple analytical profiles. We also verified by visual inspection that no source shows strong Balmer absorption features, which are often observed in high-$z$ LRDs and local analogues (see e.g. \citealt{ji2026lord}).

\begin{figure}[h!]
\centering
\includegraphics[width=0.9\linewidth,clip]{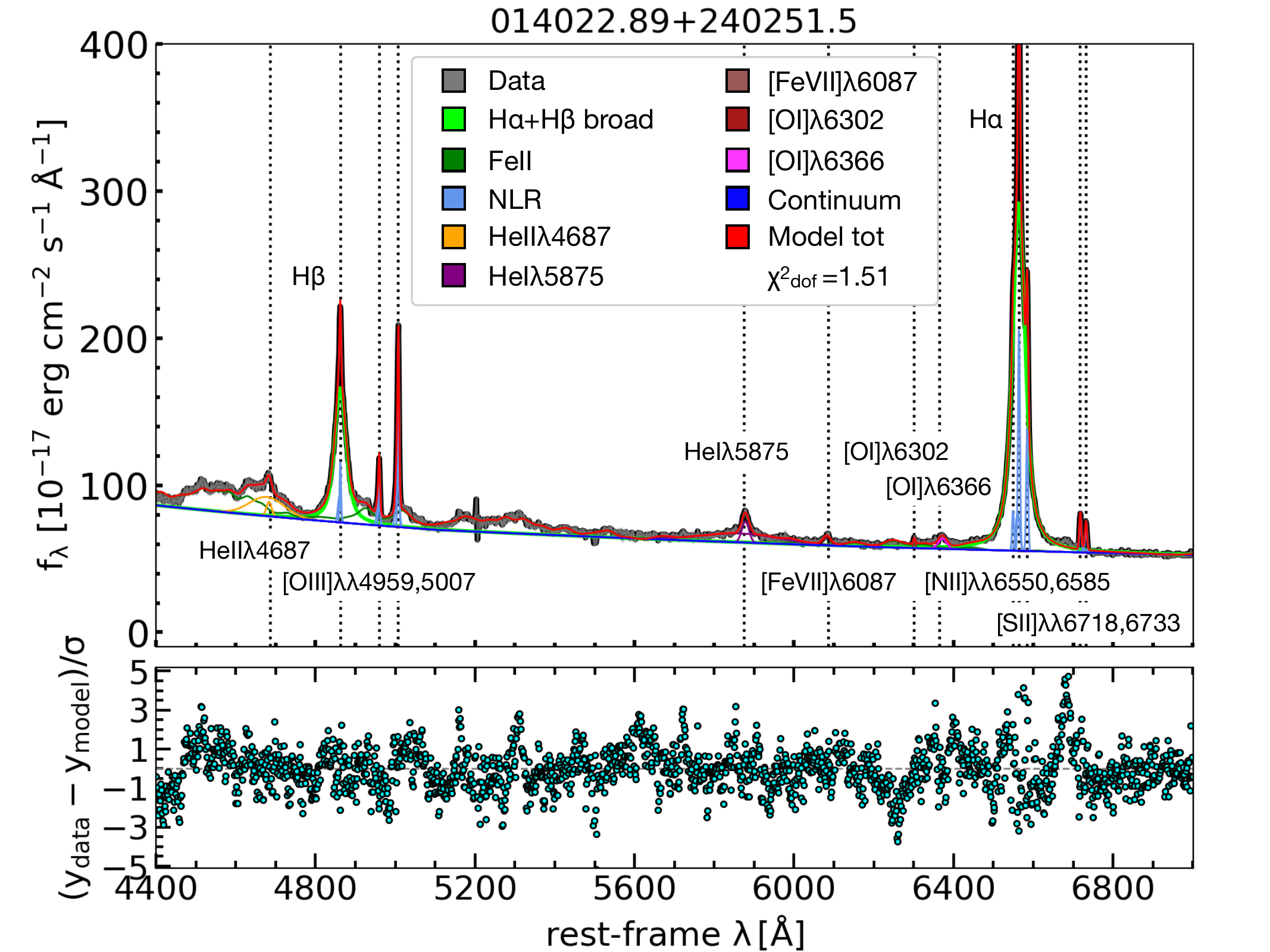}
\caption{Example of a spectral fit, here using a Voigt profile for the Balmer lines. Different components are labelled accordingly. Dotted lines mark the expected line wavelengths. The main residuals are the \Feii bump at $\sim$4500~\AA, which is not optimally reproduced, and the bump on the red wing of \Ha at $\sim$6700~\AA.}
\label{fig:ex_spec_fit}
\end{figure}

A realistic uncertainty array is key to gauging the actual fit quality and performing a meaningful model selection. To assess the reliability of the default SDSS uncertainty array, we checked the distribution of $\rm {\langle \sigma_{f}\rangle}/std(f)$, where $\langle \sigma_{f}\rangle$ is the mean of the uncertainty array and $\rm{std(f)}$ is the standard deviation of the flux, both evaluated in narrow, emission-line-free windows centred at 5100~\AA, 5500~\AA, 6200~\AA, and 6900~\AA. The resulting distribution is symmetric in logarithmic scale, with a mean of $\simeq 1.4$ and a standard deviation of 0.1 dex. Taking the empirical estimate as the ground truth, the default uncertainties are typically overestimated by 10--80\%. To obtain a more reliable uncertainty array for each object, we assumed that i) the analytical continuum adopted in each run reasonably describes the intrinsic continuum, and ii) the per-pixel uncertainty distribution is Gaussian, expressing the continuum model in linear form (see e.g. \citealt{andrae2010error}). Under these premises, we first fit the continuum alone in the line-free windows, and then scaled the uncertainty so that the chi-square per degree of freedom (\CHIdof) equals unity. We refer to this approach as `uncertainty regularisation'\footnote{This procedure implies that the absolute uncertainty for each source is slightly different across runs. This does not affect our results, since models are only compared within the same run.}. None of our results hinges on this procedure: an additional run with the RUN2 framework but the standard SDSS pipeline uncertainties yields the same trends (Appendix~\ref{app:no_unc_rescale}). We then performed the global fits, including all components, on the full spectra. An example is shown in Fig.~\ref{fig:ex_spec_fit}.

Finally, we note that pinpointing the effect of each parameter (continuum functional form, outflow boundaries, minimisation method) on the resulting broad-line shape would require a dedicated run. As the computational cost of this approach increases exponentially, we explored multiple variations at once, motivated by our goal of identifying systematic trends at the population level. While the best-fit broad-line model of individual objects may change across runs, the main trends emerge clearly in all of them, as shown in the following.

\section{Results}
\label{sec:results}

\subsection{The best fitting model}
\label{sec:bestfit_model}
Defining an objective criterion to select the best-fit model is trivial for a well-specified model with realistic uncertainties. However, it becomes less straightforward when fitting relatively high-S/N spectra with simple analytical profiles that might not capture the complexity of the BLR kinematics. Furthermore, the sample size and the number of models and boundary conditions examined make an individual analysis not only inconsistent but also infeasible.

We therefore selected the best-fit model for each source within each run as follows. As routinely done in spectroscopic analyses of large samples (e.g. \citealt{netzer2007cosmic, shen2008biases, trakhtenbrot2012black}), we set a maximum acceptable \CHIdof to avoid both catastrophic failures of the fitting pipeline and sources for which none of the explored models provides a decent fit. We adopted a fiducial threshold of 4, and show in Appendix~\ref{app:chi2dofmax} that the main trends are unaltered for other choices. The fraction of sources above this threshold varies slightly across models and runs, being on average $27\%$ in RUN1, $16\%$ in RUN2, $22\%$ in RUN3, and $11\%$ in RUN4. While this threshold is admittedly arbitrary, there are both physical and technical reasons why our best-fit \CHIdof distribution is shifted from unity. First, slight asymmetries and bumps in the continuum and faint lines not included in the model appear as significant deviations even after our uncertainty regularisation (see e.g. Fig~\ref{fig:ex_spec_fit}). Indeed, the intimate shape of the broad lines, as well as of all the other lines and features in the optical range, is hardly describable by simple analytical functions. This is exacerbated by the quality of our dataset, higher than the average of the survey. Secondly, since the modelling setup is the same for the whole sample, faint emission features not included in the model, or peculiar features present in some sources, also increase the \CHIdof. Masking these regions is not a viable solution, as it might remove spectral windows that are relatively line-free for most of the sample and key to anchoring the continuum. The \Feii pseudo-continuum also plays a major role in increasing the \CHIdof: while the single template adopted is a decent approximation for survey-quality spectra, it might fall short for high-S/N spectra or sources with peculiar \Feii profiles. A set of multiple templates could in principle partly address this, but besides a substantial increase in computational time (a factor of $\sim 6$), multiple theoretical templates introduce further degeneracies, especially with \Hb (whose velocity offsets are tied to \Ha) and with \oiii. In light of these considerations, we empirically tested increasingly stricter cuts on the maximum acceptable \CHIdof, down to 2. In all cases the reported trends remain unchanged (Appendix~\ref{app:chi2dofmax}). When the broad-line model fails to satisfactorily reproduce the data, the fit tends to compensate by broadening and shifting the NLR components to extreme values. We therefore excluded from the comparison all models in which the NLR core or outflow components hit the velocity shift or velocity dispersion boundaries. We further excluded all models where the broad \Hb flux exceeded the \Ha one, as these represent unphysical conditions in which the whole \Ha emission is reproduced by the NLR and outflow components. If all models encounter one of these limitations, the best-fit model is set to `none'.

\begin{figure}[h!]
\centering
\includegraphics[width=0.9\linewidth,clip]{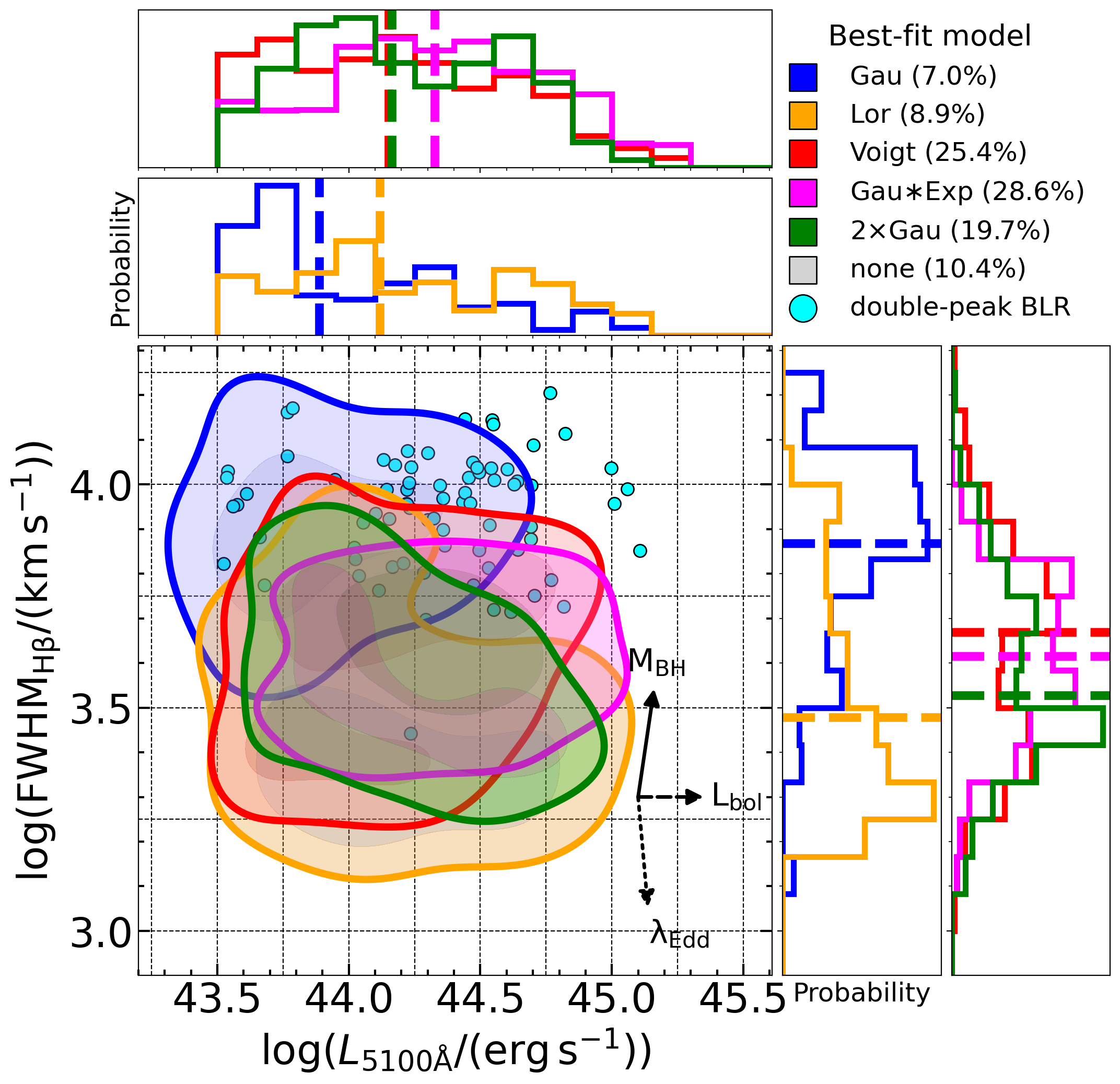}
\caption{The parameter space and the loci occupied by the different best-fit models. Thick lines enclose 70\% of the sources with the corresponding best-fit model. Marginal distributions are shown in the side panels, where dashed lines mark the median values. Sources with double-peaked BLRs (excluded from these fits) are shown as cyan dots.}
\label{fig:bestfit_parspace}
\end{figure}

After the fiducial \CHIdof cut and the exclusion of models hitting kinematical boundaries, we ranked the models according to the Bayesian Information Criterion (BIC; \citealt{schwarz1978estimating}). This parameter is frequently used to compare spectral models (see e.g. \citealt{brazzini2026little} and references therein) since, besides encapsulating how well a model fits the data, it penalises model complexity. A difference of $\Delta$BIC=10 between two models is regarded as strong evidence in favour of the one with the lower BIC (see table 6 in \citealt{raftery1995bayesian}). We considered all models within $\Delta$BIC=10 as statistically equivalent, and sources with multiple best-fit models were counted once for each, while keeping the same total weight per source. Fig.~\ref{fig:bestfit_parspace} shows, the result for RUN2. The analogous parameter spaces for the other runs are presented in Appendix~\ref{app:runs}, and all the trends discussed here apply to them as well. Different colours mark the loci where each model preferentially resides, with contours enclosing 70\% of the sources sharing the same best-fit model.

Gaussian profiles (blue contours) preferentially reside at high \FWHM, and Lorentzian ones (orange contours) at low \FWHM, while all the other models mostly overlap at intermediate widths. This behaviour is emphasised by the colour-coded histograms in the side panel, where the median values are also marked. Notably, the trend is mostly vertical, as little or no such stratification is observed along the \Lopt axis. This holds in all runs, with a slightly shallower vertical trend in RUN4, possibly due to the more flexible polynomial continuum. This is made evident by the evolution of the median values highlighted in the side histograms. The legend in Fig.~\ref{fig:bestfit_parspace} reports the fraction of sources for which each model is the best fit. While the exact fractions change from RUN to RUN, the vertical trend holds regardless.

We tested the robustness of this result in several ways. First, selecting only the single lowest-BIC model in cases of multiple statistically equivalent models: excluding all the others within $\Delta$BIC=10 leaves the main trends unvaried. Second, since host galaxy contamination (HGC) can be relevant in the low-luminosity tail of our sample, we checked the impact of correcting for it using the recipe of \citet[see their Eq.~1]{shen2011catalog}. As any HGC correction differentially reduces the observed \Lopt, and given the lack of strong trends along this direction, the result holds even after the correction. The same applies when using the host galaxy fraction at 5100~\AA, derived from a spectral principal component analysis, provided by the catalogue.

Lastly, we performed a further sensitivity check to understand how the bin-wise selection affects our results; to this end, we re-weighted our results according to the underlying SDSS population. Assuming that our sources are simply those with the highest S/N in each bin, we can explore how the results reflect on the larger parent population. In brief, for the $i$-th pair of values (\Lopt, \FWHM)$_{i}$, we defined a weight $w_i$ as the fraction of parent-sample sources falling within an ellipse with axes of 0.05 dex and 0.10 dex\footnote{These values are chosen to be comparable with the mean uncertainties on these quantities in the parent sample.}, which corresponds to a discrete sampling of the underlying 2D probability density function with an elliptical kernel. We then produced a mock sample of $N_{MC}$=100,000 sources: for each object, we drew $N_{i}=w_i \, N_{MC}$ values (with the weights normalised to unity) from a bivariate Gaussian distribution with mean $\boldsymbol{\zeta}_i=[\log L_{5100 \AA},\, \log \rm FWHM_{H\beta}]_{\it i}$ and diagonal covariance matrix $\Sigma_i = \mathrm{diag}\left[(0.05\,\rm dex)^2,\,(0.10\,\rm dex)^2\right]$, each time randomly picking one of the best-fit models (i.e. those within $\Delta$BIC=10 of the best one). For sources with a single best-fit model, that model was trivially picked $N_{i}$ times. The net effect is to give more weight to the more densely populated centre of the parameter space. Yet, all trends remain unvaried.

Fig.~\ref{fig:bestfit_parspace} also shows as cyan dots the sources with a double-peaked BLR in both \Ha and \Hb, identified by visual inspection, and whose \FWHM was measured with the `multi-Gaussian' approach. Notably, all these sources reside in the high-\FWHM region ($\gtrsim$ 5,000 \kms). Yet, this could be partly due to a selection effect, as double-peaked profiles with closer peaks, and hence smaller FWHM, might be hard to detect without a dedicated disc-like profile fit and, at low FWHM, the NLR components could also `fill' the space between the two horns. 

The bottom right corner of the figure marks the directions of expected increase of the different accretion parameters. These were evaluated by assuming a standard black hole mass relation of the form \Mbh$\sim \, L_{5100 \AA}^{1/2}  \,\rm  FWHM_{H\beta}^{2}$ (see e.g. \citealt{vestergaard2006determining}) and \Lbol$\sim L_{5100 \AA}^{0.8}$, based on the 5100~\AA\, bolometric correction of \citet{netzer2019bolometric}, and deriving the other quantities accordingly\footnote{For these directions to hold, the matter-to-light conversion efficiency must not depend on either \Lopt or \FWHM. Since there is no clear evidence for such a dependence, we neglected this possible effect.}. The direction of increasing \Lbol does not depend on the actual bolometric correction, as long as the latter does not include \FWHM. Notably, the strongest trend, from Gaussian to Lorentzian profiles, follows the direction of increasing \ER or, more in general, decreasing \Mbh. We discuss the physical implications of this trend in Sects.~\ref{sec:FWHM_sigma} and \ref{sec:discussion}.

\subsection{The impact of resolution and S/N on the best-fit model choice}
\label{sec:R_SNR_effect}

Both the quality of the data and their spectral resolution ($R$) play a key role in determining the best-fit model. We directly address this point with a simulation, degrading actual high-S/N spectra to lower S/N and resolution, fitting them with the same procedure adopted for the rest of the sample, and assessing the best-fit model for different combinations of S/N and $R$. We performed this test on two sources (004256.97+333601.6 and 073309.20+455506.2) with high-S/N spectra\footnote{We estimated the S/N as the median flux in a relatively line-free 100 \AA\, window at 6900 \AA, divided by the standard deviation of the flux in the same range.} (S/N$\sim$60).

\begin{figure}[h!]
\centering
\includegraphics[width=0.8\linewidth,clip]{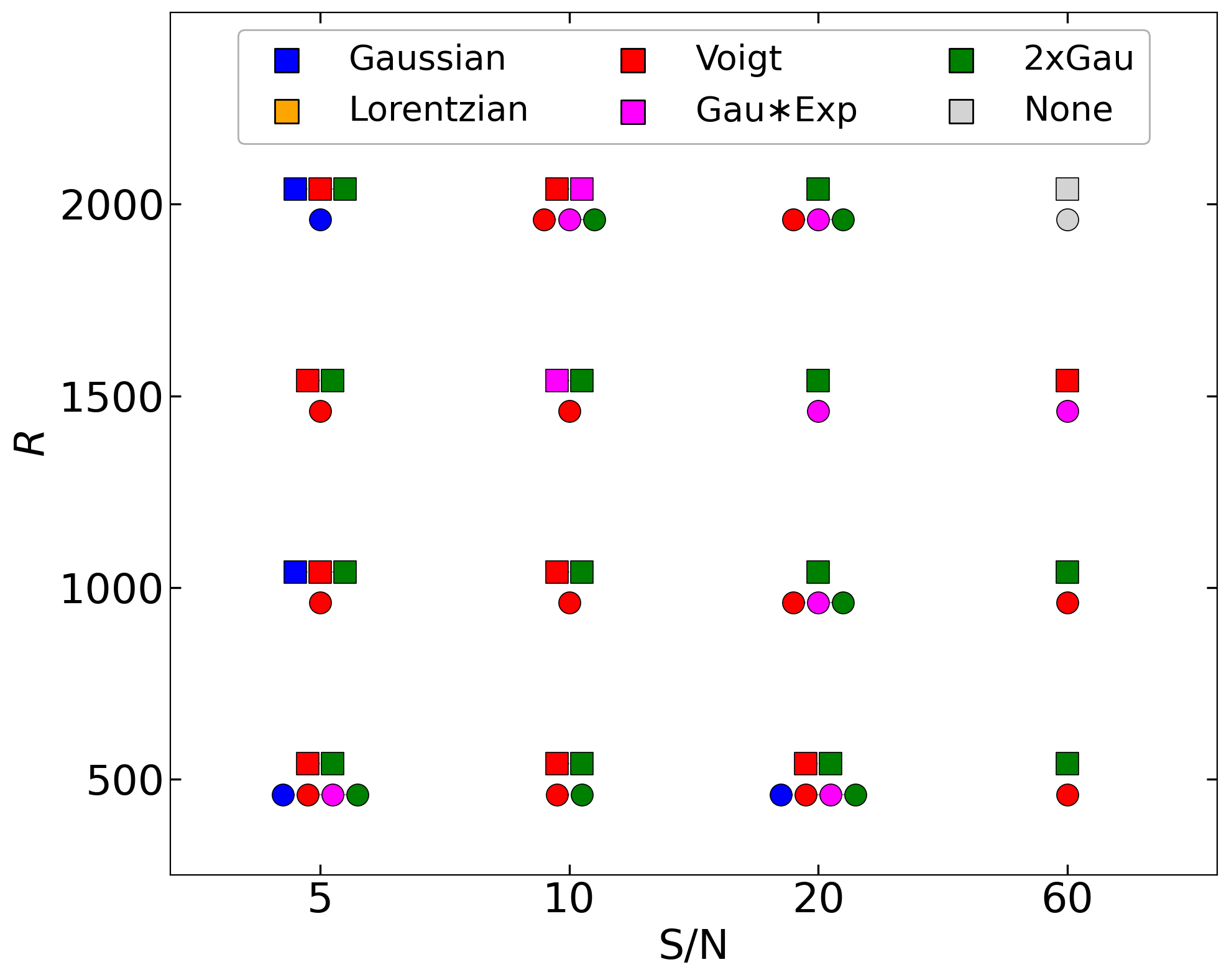}
\caption{Effect of S/N and $R$ on the best-fit broad line model. When several models are statistically indistinguishable ($\rm \Delta BIC<10$), all of them are shown, slightly shifted for visualisation purposes. Squares refer to 004256.97+333601.6, circles to 073309.20+455506.2.}
\label{fig:bestfit_models_casestudy}
\end{figure}

We degraded each spectrum to four spectral resolutions ($R$=[2000, 1500, 1000, 500]) and four representative S/N values (S/N=[60, 20, 10, 5]), where $R$=2000 and S/N=60 correspond to the native resolution and S/N of the spectra. We then fitted the simulated spectra with the same pipeline and model-selection criteria used for the main sample. As shown in Fig.~\ref{fig:bestfit_models_casestudy}, simply varying the S/N and $R$ can change the statistically preferred model. At the highest resolution and S/N, no model reproduces the line profiles, whereas at lower resolution and S/N different models become simultaneously acceptable. The results of this test once more caution against physically over-interpreting the analytical shape of the line profile.

We note that, while the preferred model changes with S/N and $R$, we assessed that the relative importance of the broad-line core with respect to the wings does not. Much of the information on the line profile is condensed in the relative weight of these two components, which can be conveniently parametrised through the ratio between the FWHM and the second moment of the line (see Section~\ref{sec:FWHM_sigma}). While the placing of the continuum or features such as the \Feii affect the $\sigma$ of the line, this ratio is a more model-independent description of the line than the mere analytical profile. In these examples, above S/N=5 the relative variation of this ratio with respect to the mean is generally less than $\sim 40\%$. In the next Section, we explore its evolution across our sample.

\subsection{The evolution of the \FWSIG ratio}
\label{sec:FWHM_sigma}

\begin{figure*}[h!]
\centering
\includegraphics[width=0.9\linewidth,clip]{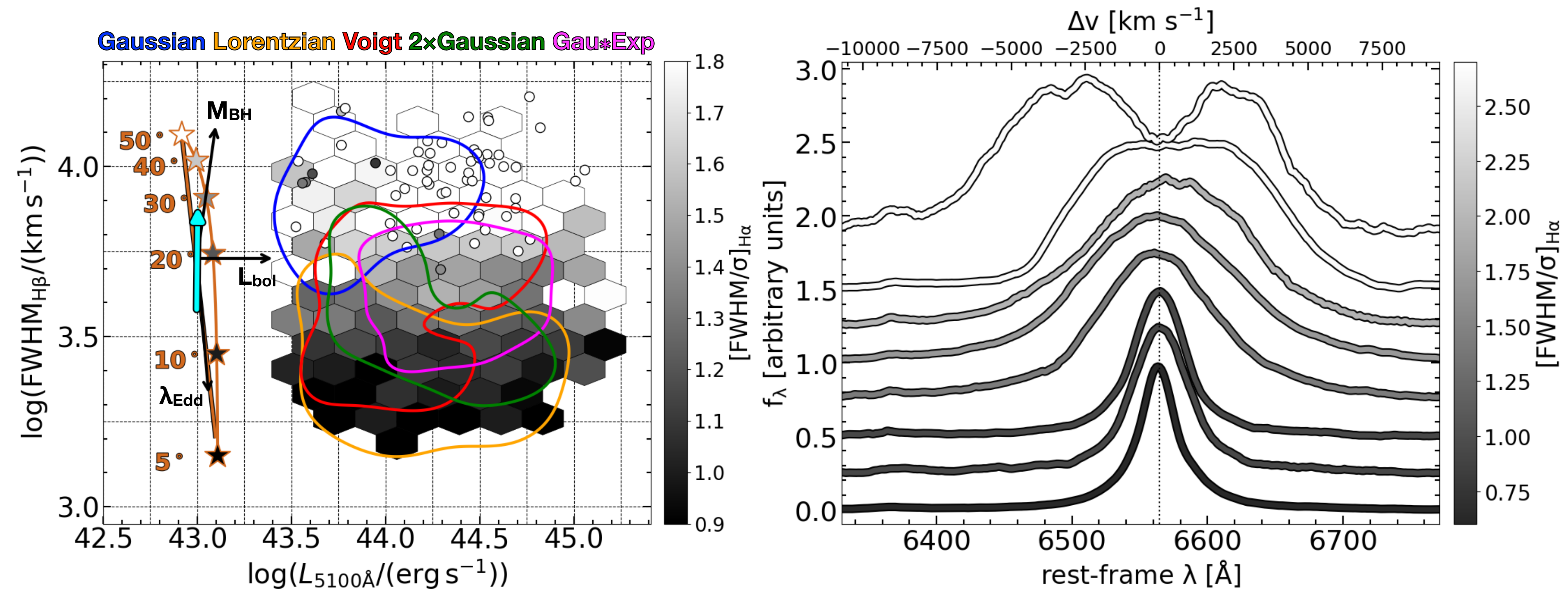}
\caption{\textit{Left:} Evolution of the \FWSIG ratio in our parameter space (binned histogram), with the contours of Fig.~\ref{fig:bestfit_parspace} overlaid. The cyan arrow shows the gradient vector, while circles mark the double-peaked sources, whose \FWSIG values mostly align with the underlying distribution. Stars highlight the trajectory of an increasingly inclined source according to the nearby label \textit{Right:} Examples of \Ha profiles colour-coded according to their \FWSIG.}
\label{fig:kinratio_plots}
\end{figure*}

The previous Sections showed that the line shape evolves mostly along the \FWHM axis, with little or no dependence on \Lopt. Moreover, the previous test highlighted that, with suitably tuned parameters, different analytical profiles can satisfactorily reproduce the same line shape. This motivates the search for a model-independent parameter to characterise the line profile and its evolution in our parameter space. Much information about the line shape can be condensed in the \FWSIG ratio (e.g. \citealt{collin2006systematic, kollatschny2013shape}), i.e. the ratio of \FWHM to the line second moment, which depends on the relative importance of the line wings with respect to the core. For instance, a Gaussian has \FWSIG=2.36, a purely exponential profile has $\rm FWHM/\sigma=\sqrt{2} \, \rm ln\,2\simeq0.98$, an edge-on rotating ring has $\rm FWHM/\sigma =2 \sqrt{2}\simeq 2.83$, while the ratio tends to zero for a Lorentzian. In plain terms, \FWSIG expresses the `boxiness' of the line profile, and can be physically associated with the relative importance of the rotational and isotropic (turbulent) velocity components. We measured this parameter from the best fit of the broad \Ha profile in the 'multi-Gaussian' approach.
The right panel of Fig.~\ref{fig:kinratio_plots} shows examples of \Ha profiles with different \FWSIG, after subtracting the NLR, \Feii, and continuum components. We show this parameter for \Ha, as it is stronger than \Hb and less affected by possible \Feii contamination, yet virtually the same direction is obtained by using \Hb. Sources with double-peaked or `boxy' \Ha profiles occupy the high end of the \FWSIG distribution, whereas `peaky' lines lie at the low end.

The clustering of Gaussian (Lorentzian) profiles at high (low) \FWHM qualitatively suggests a decrease of \FWSIG with decreasing \FWHM. Although such a decrease might appear trivial, since $\rm FWHM$ appears in the numerator, it implies that the line $\sigma$ does not vary accordingly. To assess this trend quantitatively, the left panel of Fig.~\ref{fig:kinratio_plots} shows how \FWSIG evolves across our parameter space. Here we used the `multi-Gaussian' fits of the broad \Ha profile (the stronger of the two Balmer lines) for RUN2, although analogous results are found in the other runs. \FWSIG clearly follows a mostly vertical trend, with little to no evolution with luminosity, exactly as observed with the analytical line profiles. To quantify this trend, we fitted a multi-linear relation in the form $\rm FWHM/\sigma = a_0 + a_1(\log L_{5100} - \log L_{0}) + a_2(\log FWHM - \log FWHM_{0})$, and plot in cyan the gradient of the best-fit plane, whose inclination is given by $\rm cos\theta=a_1 / \sqrt{a_1^2 + a_2^2}$ and $\rm sin\theta=a_2 / \sqrt{a_1^2 + a_2^2}$. We assign no physical meaning to this functional form, which we use only to quantify the evolution of \FWSIG in this parameter space. We refer to this graphical expedient as to the `gradient vector'. Because the widths of \Ha and \Hb are fit independently, the measurement uncertainties on their FWHM are independent. Hence, no covariant error term needs to be included when fitting the plane, and any recovered correlation reflects a genuine relationship in the data rather than an artefact of the fitting procedure. Though, for the sake of simplicity, here we neglect the $\rm FWHM-\sigma$ covariance term in the \FWSIG uncertainty budget. Concerning the possible physical driver of this trend, the gradient vector is mostly vertical, as in the case of the analytical models, falling close to the direction of increasing \ER. More broadly, as we already noted in Section~\ref{sec:bestfit_model}, this can be also interpreted as the effect of the decrease in \Mbh. From a physical perspective, this trend could be interpreted as a two-component BLR whose relative strengths vary with \Mbh (and much less with \Lbol; \citealt{zhu2009evidence}), or either different BLR geometries changing from disc-like at high \Mbh to nearly spherical at low \Mbh (\citealt{kollatschny2013shape}). 

We highlight that the line of sight inclination could also explain almost the whole \FWHM distribution, while also -- qualitatively -- justifying the evolution in the \FWSIG distribution (e.g. \citealt{goad2012broad, shen2014diversity}). We exemplify this in Fig.~\ref{fig:kinratio_plots} by means of a simple argument, where we assume an optically thick accretion disc and that \FWHM is a good proxy of the BLR rotational velocity. Hence, approximating the disc as a Lambertian radiator, we have the simple scaling $L_{\rm 5100\AA}\sim \rm cos\phi$, while the projected velocity along the line of sight scales as $\rm FWHM_{H\beta}\sim sin\phi$, where $\phi$ is the viewing angle measured from the accretion disc axis supposedly coaxial with the BLR (see also Fig.~\ref{fig:sketch}). Hence, if we consider a source at low \FWHM to be observed from a nearly face on viewing angle, we can predict its trajectory in the \FWHM--\Lopt parameter space due to inclination alone. We show the track for inclinations between $\phi = 5^{\circ}-50^{\circ}$ for a putative source at $L_{5100\AA}(\phi=5^{\circ})=1.3\times 10^{43}$ \ergs and $\rm FWHM_{H\beta}(\phi=5^{\circ})=1400$ \kms as stars in left panel of Fig.~\ref{fig:kinratio_plots}). We stress that these angles have only been chosen for the sake of illustration, and an even better agreement with the gradient vector would be obtained by suitably tuning the maximum and minimum inclination angles. The direction of average displacement is close to the direction expected for increasing \ER, suggesting that a decrease in inclination (smaller $\phi$) could also be disguised as an increase in \ER because of the narrower observed \FWHM and vice versa. In this picture, `peaky' line profiles are preferentially observed at low inclinations (and \FWSIG), whereas `double-peaked' profiles (with high \FWSIG) are most likely observed at high viewing angles. In the next Section, we test this scenario.

\subsection{Testing the inclination scenario}
\label{sec:o3_inclination}
Although the inclination of an AGN can occasionally be determined with decent accuracy (e.g. in the presence of a radio jet; \citealt{jarvis2006orientation}), the viewing angle is generally unknown. However, the equivalent width (EW) of \oiii, emitted on NLR scales, can be used, to some extent, to infer some information on the inclination. Assuming that the (isotropic) \oiii emission is a suitable proxy of the AGN bolometric luminosity, the \oiii EW distribution can be reproduced by a core due to random inclinations plus a high-EW power-law tail associated with highly inclined lines of sight (e.g. \citealt{risaliti2011_o3, bisogni2017_o3}).

Recently, \citet{ren2024prior} performed a principal component analysis to decompose AGN and galaxy emission on the SDSS-DR16Q sample. The authors ran an additional set of spectral fits and provided a supplementary catalogue to the \citet{wu2022catalog} one containing both the \FWHM and the $\sigma$ of the broad \Ha and \Hb lines. We took advantage of this supplementary information to test whether sources likely observed at high inclinations show systematically different broad-line profiles\footnote{Owing to the broad-line nature of our QSOs, the viewing angle is in any case expected to be $\lesssim 40^{\circ}-60^{\circ}$ at most, due to the obscuring torus (see e.g. \citealt{zhuang2018infrared}).}. To this end, we assembled a supplementary sample by selecting all sources at $z\leq0.35$ with $44.0<\log(L_{5100}/{\rm erg\,s^{-1}})<46.5$ that pass the same quality cuts on the broad \Ha and \Hb components adopted for the main sample. From these, we picked sources with reliable \oiii measurements by further requiring a fractional uncertainty $\leq10\%$ on $L_{5100}$ and $\leq25\%$ on the core \oiii flux (i.e. neglecting the outflow component), and a host-galaxy fraction at 5100\,\AA\ below 50\%, so that the \oiii EW is not strongly diluted by the stellar continuum. We then split this sample into a high-EW \oiii sample (EW\oiii$>$60\,\AA) and a control sample (EW\oiii$\,\leq\,$40\,\AA). The high-EW thresholds place the sources in the power-law tail of the EW distribution, preferentially populated by highly inclined sources (see Fig.~1 in \citealt{risaliti2011_o3}), while choosing EW\oiii$\leq$ 40\,\AA\, leaves a gap that limits cross-contamination due to EW uncertainties. The high-EW and the control sample contain about 90 and 1200 sources. We stress that neither selection is informed by the position of the sources in the \Lopt--\FWHM parameter space nor by their line shape.

As shown in Section~\ref{sec:R_SNR_effect}, the exact best-fitting model depends on observing conditions such as spectral resolution and S/N, whereas \FWSIG is barely affected by them and is thus a more robust descriptor of the line profile. We therefore directly compared the \FWSIG distributions of the broad \Ha of the high-EW and normal-EW \oiii samples, which are disjoint by construction. Both a one-sided Mann--Whitney U test and a one-sided Welch's t-test on $\log(\rm FWHM/\sigma)$ reject the null hypothesis of no difference between the two samples, in favour of larger \FWSIG in the high-EW sample, with $p\ll10^{-3}$. As these tests do not account for the measurement uncertainties on \FWSIG, we also directly fitted the two distributions including them. Since both are roughly log-normal, we modelled each as a Gaussian in $\log(\rm FWHM/\sigma)$ with mean $\mu$ and intrinsic dispersion $\delta$, convolved with the uncertainty of each source. The high EW\oiii sample has a systematically larger mean \FWSIG ($\mu=0.10\pm0.02$) than the control sample ($\mu=0.01\pm0.01$), at $\sim 4 \, \sigma$ in Gaussian approximation. We show the two distributions and the results of this fit in Fig.~\ref{fig:fwhm_sigma_highEWO3}. We tested the robustness of this result, by choosing different values for the EW\oiii threshold to select the high EW\oiii sample (using 40\,\AA, 50\,\AA, 70\,\AA) as well as using the full \oiii profile (i.e. including the possible outflow component) and relaxing the quality cuts on the \oiii measurements. Furthermore, since the catalogue does not provide the covariance between the FWHM and $\sigma$ uncertainties, which we expect to be positively correlated, we propagated the uncertainties assuming correlation coefficients between 0 (independent errors) and a maximal value of 0.9. None of these changed our results. 

\begin{figure}[h!]
\centering
\includegraphics[width=0.9\linewidth,clip]{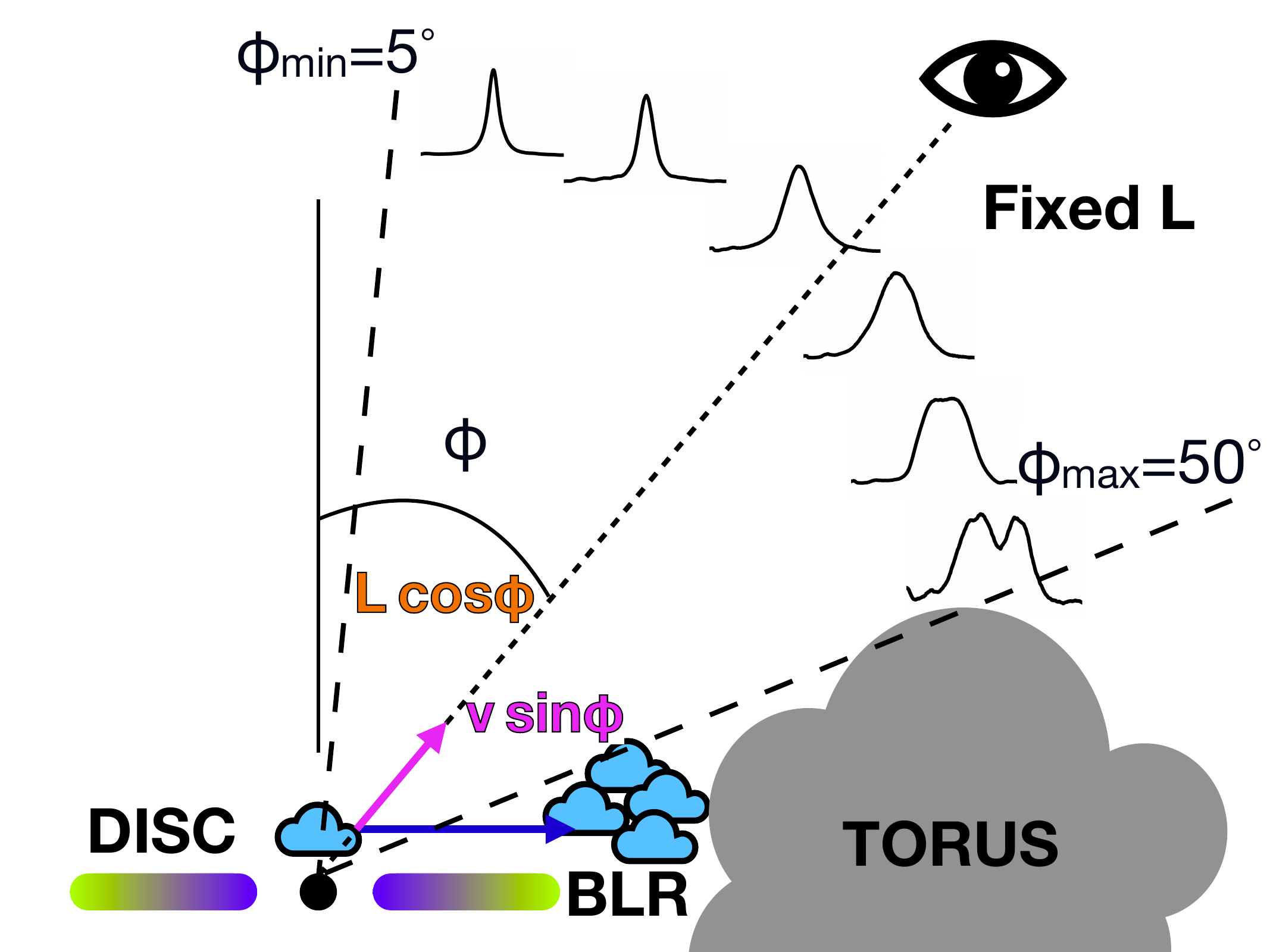}
\caption{Sketch of the evolution of the broad line profiles at fixed luminosity -- taken from right panel of Fig.~\ref{fig:kinratio_plots} -- for different viewing angles (not to scale). Maximum and minimum values of $\phi$ are representative of the plausible inclinations.}
\label{fig:sketch}
\end{figure}

This, and the other results presented so far, are consistent with an inclination dependence of \FWSIG distribution, which we outline in Fig.~\ref{fig:sketch}. At fixed luminosity, the evolution of the line profile is mostly governed by the viewing angle: `peaky' (low-\FWSIG) profiles are associated with nearly polar lines of sight, while double-peaked profiles are found at the opposite end, where high-EW \oiii sources are preferentially located, as a consequence of the larger projected velocity along the line of sight. In a forthcoming publication we will explore this theme in greater detail, together with its implications for estimating quasar energetics.

\section{A comparison with the Balmer lines of \jwst-discovered broad line AGN}
\label{sec:exp_profile}

Our sample provides a natural reference to relate the findings on broad Balmer lines in \jwst-selected AGN to typical optically selected quasars. One of the most discussed claims about this abundant high-redshift population is that their broad \Ha profiles are often well reproduced by exponential wings (see e.g. \citealt{torralba2026warm} and references therein). In the picture where the AGN is enshrouded by a gas cocoon (\citealt{rusakov2026little} or similar frameworks), exponential wings are interpreted as a consequence of electron scattering in this dense medium, which broadens the intrinsically narrower (some hundred \kms) Gaussian profile produced by the BLR rotation.

In our sample, the Gaussian $\ast$ Exponential is the statistically preferred model in a sizeable fraction of sources ($\sim$20\%), with slight variations depending on the run and maximum allowed \CHIdof. It is therefore worth checking whether these sources share any of the typical features of their \jwst-detected counterparts. We defined the subsample to compare with LRDs by selecting all sources passing our fiducial \CHIdof cut for which the Gaussian $\ast$ Exponential model is preferred in all runs. We further required a scattering fraction $\geq$0.5 (see Appendix~\ref{app:kinematical_bounds}), to ensure that the exponential component of the line profile is not negligible. This intersection yields 42 sources when considering RUN1, RUN2, and RUN3, but just 10 when RUN4 is added. This once more highlights how strongly the details of the continuum and fitting routine affect the best-fit model selection. We refer to these two subsamples as `RUN123' and `RUN1234', respectively. In this Section, we compare both with the expectations for LRDs in terms of their optical spectral properties (including the Balmer break strength, the slope of the continuum and the fraction of Balmer absorptions) and X-ray weakness.

\subsection{Optical continuum properties}
\begin{figure}[h!]
\centering
\includegraphics[width=0.9\linewidth,clip]{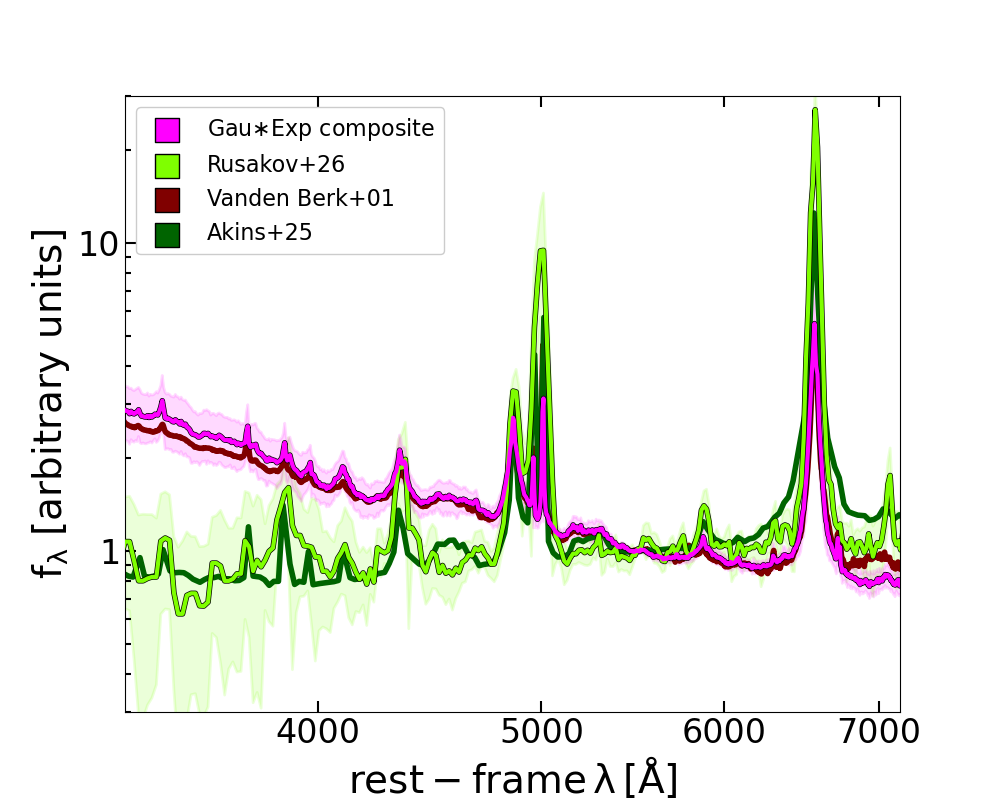}
\caption{Composite spectrum of our sources with exponential Balmer wings compared with other reference stacks. We show the `RUN123' composite, which includes more sources; the `RUN1234' one is extremely similar. Shaded areas represent the 16--84 semi-interpercentile range per spectral channel. All spectra are scaled by their 5500 \AA\, monochromatic flux. The difference in the continuum is apparent.}
\label{fig:expg_composite}
\end{figure}

LRDs are generally selected through photometric cuts isolating their peculiar `V-shaped' SED (see e.g. \citealt{degraaf2025little} and references therein). In Fig.~\ref{fig:expg_composite} we compare the composite spectrum of the `RUN123' subsample with other composites: in green, that of the sources in \citet[R26]{rusakov2026little} best fitted by exponential wings broadening a Gaussian core (their `fiducial model'); as a reference for \jwst-discovered type 1 AGN, the median stack of the COSMOS-Web LRDs from \citet{akins2025cosmos}; and, as a local comparison, the SDSS QSO composite of \citet{vanden2001composite}, which almost overlaps with ours.

Besides the differences in line profiles, which should not be over-interpreted due to the different spectral resolutions and since stacking does not preserve the shape of individual profiles (see e.g. Section 5.2 in S26), the continua appear fairly different, with our sample being significantly bluer in the rest-frame near-UV than the LRDs. We quantified this through the slope of the power law joining the rest-frame 3500 \AA\, and 5500 \AA\, fluxes, $\alpha_{\lambda, 3500\AA-5500\AA}$, with limits chosen to ensure spectral coverage in all sources. The `RUN123' (`RUN1234') subsample has a mean and error on the mean of $\langle\alpha_{\lambda, 3500\AA-5500\AA}\rangle=-1.95\pm0.08$ ($\langle\alpha_{\lambda, 3500\AA-5500\AA}\rangle=-1.79\pm0.14$), while the R26 sample of LRDs has $\langle\alpha_{\lambda, 3500\AA-5500\AA}\rangle=1.07\pm0.58$, where the larger uncertainty reflects both the smaller sample size (7 objects) and the spread in spectral shapes and Balmer break strengths. For comparison, the SDSS QSO and COSMOS-Web LRD templates have slopes of $\langle\alpha_{\lambda, 3500\AA-5500\AA}\rangle=-1.83$ and $\langle\alpha_{\lambda, 3500\AA-5500\AA}\rangle=0.38$, respectively, over the same range. A two-sided Welch's t-test (\citealt{welch1947generalization}) rejects the null hypothesis that our exponential-profile sources and those in R26 have the same mean slope, with a p-value of $\leq2\times 10^{-3}$ for both the `RUN123' and `RUN1234' samples, while a Mann-Whitney test (\citealt{mann1947test}) gives an even lower p-values for both samples.

A similar argument applies to the Balmer break strength, defined as the ratio between the 4000 \AA\, and 3600 \AA\, continuum fluxes, which we compared between the exponential-profile subsample, the rest of the sample, and the LRDs. We find no significant difference between the Balmer break distributions of the exponential-wing subsample and the parent sample, either including or excluding all the exponential candidates. However, both the `RUN123' and `RUN1234' subsamples have significantly weaker Balmer breaks than the R26 distribution, with means $0.75\pm0.01$ and $0.77\pm0.02$ respectively for RUN123 and RUN1234 against $1.64\pm0.22$, implying p-values  $\ll0.01$ for the previously mentioned tests.

We also tested the significance of the difference in the incidence Balmer absorptions between these samples. We compared the fraction of sources with \Ha absorption in S26 (13/32 objects) and R26 (3/7 objects) with that of our `RUN123' subsample (0/42). Under the null hypothesis that the samples are drawn from the same distribution, a Fisher exact test shows that the difference in absorption detection fractions is statistically significant with p-values $\leq 2\times10^{-3}$ for `RUN123' with respect to both the other samples. The same test on the `RUN1234' subsample only reaches p-values of 0.02 and 0.05 when compared to S26 and R26 respectively, likely because of its small size (only 10 objects) rather than to an intrinsically different distribution.

\subsection{X-ray properties}
One of the most defining properties of \jwst-discovered AGN is their widespread X-ray weakness (\citealt{maiolino2025jwst}), with hard X-ray bolometric corrections more than an order of magnitude larger than those of typical optically selected broad line AGN of similar luminosity. To assess whether sources with exponential Balmer profiles are systematically X-ray weak, we used the \lxluv relation (see e.g. \citealt{lusso2017quasars} and references therein) as a benchmark. Sources unobscured in both the X-rays and the UV, with an efficiently coupled accretion disc and X-ray corona, are expected to lie along this relation, whereas X-ray obscured sources, or those with an intrinsically weak corona, drop significantly below it (e.g. \citealt{nardini2019most}).

We cross-matched the main sample with the XMM-Newton Serendipitous Source Catalog (4XMM-DR14; \citealt{webb2020xmm}) using a 3\arcsec\ matching radius. After accounting for the Eddington bias (see e.g. Section 5.3 in \citealt{lusso2020quasars}), the match returned 40 sources, i.e. $\sim 4\%$ of the sample. Unfortunately, only 3 exponential-wing candidates (out of which one in the `RUN1234' subsample) have X-ray coverage. We performed an analogous search on the available observations by eROSITA (extended
ROentgen Survey with an Imaging Telescope Array; \citealt{predehl2021erosita}). However, the match of the 140 deg$^2$ eROSITA Final Equatorial-Depth Survey (eFEDS) AGN Catalog (\citealt{liu2022erosita}) with our sample, after accounting for the Eddington bias, returned no results. We derived the UV and X-ray monochromatic luminosities (at 2500 \AA\, and 2 keV, respectively) with the approach described in \citet{lusso2020quasars}, to which we refer the reader for details, and performed a log-linear regression of the \lxluv relation in flux--flux space to avoid any redshift dependence. We consider as X-ray weak the sources lying at least one intrinsic dispersion below the best-fit relation. The best-fit slope is $\gamma=0.55\pm0.19$, perfectly consistent, albeit the larger uncertainty, with the value for the lowest redshift bin ($\langle z \rangle$=0.38) of \citet{lusso2020quasars}, $\gamma=0.55\pm0.09$. The three sources with exponential profiles lie within the -- large -- dispersion (0.47 dex), and are not X-ray weak. The most distant from the best fit is at -0.27 dex: even adopting the dispersion from the analogous redshift bin from \citet{lusso2020quasars}, only this source would be barely weak at $\sim 1 \, \sigma$.

Lastly, we compared the photon index ($\Gamma$) distributions of the parent sample and of the exponential-profile sources with the expectations for typical QSOs. The photon index provides key information on the disc--corona coupling: QSOs with efficiently interacting UV and X-ray emitting regions have $\Gamma$ distributions peaking at $\Gamma\simeq 1.9-2.0$, with a standard deviation $\sigma_{\Gamma}\simeq 0.3$ (e.g. \citealt{scott2011new}). For \textit{JWST}-discovered AGN, extremely steep photon indices (median $\Gamma$=3.1 for instance in \citealt{pacucci2024mildly}), possibly associated with super-Eddington accretion, have been proposed to explain their X-ray weakness. Although our $\Gamma$ values are derived photometrically (see Section 4 of \citealt{lusso2020quasars} for a discussion), the total sample has a mean and standard deviation of $\langle \Gamma \rangle=1.95\pm0.54$, in line with expectations for typical type 1 AGN. The exponential-profile sources with X-ray data have photon indices between 2.1 and 2.3, consistent with the typical values of both our sample and the general broad line AGN population, further arguing for standard properties of these sources.

In light of these comparisons, while electron scattering within the dense cocoon scenario might produce exponential wings in LRD, such profiles are not exclusive to this physical picture. Local QSOs with exponential Balmer profiles, albeit perhaps less extreme in terms of scattering fractions, than in \textit{JWST}-selected AGN, do not share most of the typical LRD features. This aligns with recent studies (e.g. S26,\citealt{madau2026wings}) showing that a combination of different line profiles (e.g. Gaussian, Lorentzian), likely mimicking the actual stratification of the BLR, can be well reproduced by an exponential profile even in the absence of electron scattering.

\section{Discussion}
\label{sec:discussion}

Using high-quality SDSS spectra, we modelled the broad \Ha and \Hb lines of a large sample of optically selected quasars with different analytical profiles, to relate the line shape to the parameters characterising the nuclear activity.

The structure and kinematics of the BLR remain debated. Reverberation mapping places it inside the dusty torus (see e.g. \citealt{ayubinia2025scaling} and references therein), whose inner face, close to the sublimation radius, is a natural candidate for the BLR's outer edge (\citealt{suganuma2006reverberation}). From there, it stratifies towards the BH with strong gradients in density and/or ionisation parameter (e.g. \citealt{clavel1991steps, baskin2014radiation, feng2025reverberation}). While the BLR is commonly pictured as clouds in bulk Keplerian rotation with possible radial and/or isotropic motions (\citealt{sturm2019}), it may also arise from a (failed) disc wind, at least for the low-ionisation lines (e.g. \citealt{naddaf2022radiation}). This interpretation is supported by evidence of kinematically distinct components in the broad lines of several sources (e.g. \citealt{nagoshi2024probing, feng2025reverberation}). Since different geometries and kinematics can produce similar profiles, single-epoch spectra alone cannot pin down the BLR structure; our aim was instead to identify the drivers of the diversity in broad-line shapes. In the \Lopt--\FWHM plane, Gaussian profiles are preferred at high \FWHM and Lorentzian ones at low \FWHM, while Voigt, double-Gaussian, and Gaussian$\ast$Exponential profiles occupy largely overlapping intermediate regions. We find little or no dependence on the monochromatic luminosity, in line with recent BLR dynamical modelling works (\citealt{villafana2026can}).

Independently of the adopted profile, this trend reflects an increase of \FWSIG with \FWHM, as previously found (e.g. \citealt{kollatschny2013shape, shen2014diversity}). Since \FWSIG measures the relative weight of rotational and isotropic motions, its evolution can arise from two non-exclusive effects: i) an intrinsic one, whereby BLRs around smaller BHs (i.e. at higher \ER for fixed luminosity) have larger isotropic-to-rotational velocity ratios; and ii) a projection effect whereby BLRs characterised by similar velocity fields are are observed at different viewing angles. The direction of the \FWSIG evolution in our parameter space aligns with increasing \ER or, more broadly, decreasing \Mbh. This places it naturally within Eigenvector 1, generally interpreted as a \ER sequence (\citealt{boroson1992emission}; see also \citealt{marziani2010broad}), although how \ER shapes these correlations remains unclear. Physically, higher accretion rates favour strong disc winds (\citealt{proga2004dynamics, risaliti2010non}), which inject energy and momentum on BLR scales (\citealt{risaliti2005highly, tombesi2010evidence, nardini2015black}). These winds may enhance the isotropic velocity component at the expense of the ordered rotation (e.g. \citealt{gravity2026}), lowering \FWSIG. Radial motions are indeed found by dynamical modelling of the BLR (e.g. \citealt{stone2025sdss}), and \citet{villafana2026can} report a marginal (2$\sigma$) correlation of the line shape with \ER, but none with inclination.\footnote{Their sample spans only \FWSIG$\,\sim$1.6--3.2, avoiding low values, which may partly explain the lack of a correlation with the viewing angle.} Similarly, \citet{kollatschny2013shape} proposed that more massive BHs host flat, fast-rotating BLRs, and less massive ones slowly rotating, nearly spherical BLRs.

Inclination is the other main candidate (\citealt{shen2014diversity}). In a flattened -- disc like -- BLR, projection reduces the observed rotational velocity while leaving the isotropic component unchanged, so lower viewing angles imply both lower \FWHM and lower \FWSIG (Fig.~\ref{fig:sketch}). Although the viewing angle is rarely measurable for individual objects, several arguments support its relevance. Simple projection effects can span almost the whole observed \FWHM distribution (Fig.~\ref{fig:kinratio_plots}). Moreover, the \FWSIG distribution of high-EW \oiii quasars, preferentially observed at larger inclinations (\citealt{risaliti2011_o3, bisogni2017_o3}), is significantly shifted towards higher values. While this does not constrain intermediate viewing angles nor exclude a role of \ER, it is consistent with an inclination evolution. Lastly, the model proposed by \citet{risaliti2026thin} which successfully explains the Baldwin effect (\citealt{baldwin1977}) in several thousand bright blue SDSS quasars requires a very narrow \ER distribution (standard deviation $\simeq$0.1--0.2\,dex). If this framework applies to our sample, drawn from the same parent population and selected only on S/N, \ER has little room to drive the line-shape changes, and \Lopt becomes a proxy for \Mbh.

Finally, we caution that the analytical shape of broad Balmer lines should not be over-interpreted. This caveat applies to optically-selected quasars, yet likely extends to other broad line AGN, including the LRD and LBD population. In the BH$^{*}$ scenario (e.g. \citealt{naidu2025black, degraaf2025little}), a dense BLR with near-unity covering factor acts as a stellar-like atmosphere: electron or even resonant scattering broadens the lines, while the dense gas produces the strong Balmer break (e.g. \citealt{degraaf2025remarkable}) and absorbs the X-rays (e.g. \citealt{begelman2026little}). In this framework, exponential profiles are therefore considered as a distinctive signature of the presence of electron scattering (e.g. \citealt{rusakov2026little}). This uniqueness has been questioned (e.g. \citealt{brazzini2025ruling}, S26), since a superposition of non-exponential profiles, as expected from a stratified BLR, is also well fit by an exponential (see Sect.~5.1 in S26), and in a broad range of possible BLR parameters (\citealt{madau2026wings}). We showed that exponential wings can be statistically preferred even for typical low-$z$ quasars lacking all the LRD hallmarks. Hence, while exponential profiles may be expected within the BH$^*$ scenario, they cannot alone be taken as proof of it. Furthermore, if LRDs and LBDs and the sources in our sample share similar BLR kinematics, the tentatively larger broad-line widths reported for LRDs compared to LBDs (\citealt{barrufet2026beyond}) may reflect a more edge-on average line of sight in the former population (e.g. \citealt{madau2026little}).

\section{Conclusions}
\label{sec:conclusions}
We analysed the broad \Ha and \Hb profiles of $\sim$1000 high-S/N SDSS quasars, fitting five analytical profiles across four spectral decompositions, together with a non-parametric multi-Gaussian description. Our main conclusions are:

\begin{itemize}

    \item The preferred profile is set by \FWHM, with little dependence on \Lopt: Gaussian profiles dominate at high \FWHM, Lorentzian ones at low \FWHM, and Voigt, double-Gaussian and Gaussian$\ast$Exponential profiles at intermediate widths. The incidence of each model depends on the fit details (mainly the continuum and the NLR kinematic boundaries), but the trend appears in all runs. It is robust against the chosen \CHIdof threshold, host-galaxy contamination, and re-weighting to the parent SDSS population.

    \item The choice of the analytical best-fit profile is fragile: the preferred profile changes substantially when degrading high-S/N, high resolution spectra and several models might become statistically equivalent. Analytical shapes should therefore not be physically over-interpreted, whereas non-parametric measures such as \FWSIG provide a more robust description.

    \item \FWSIG decreases with decreasing \FWHM, i.e. the rotational velocity component of the BLR loses weight relative to the isotropic one along the line of sight. In the \Lopt--\FWHM plane this trend points towards decreasing \Mbh (increasing \ER at fixed luminosity). However, decreasing inclination relative to an equatorial BLR -- between suitably chosen viewing angles -- produces a displacement in nearly the same direction and can span most of the observed \FWHM range. High-EW \oiii quasars, preferentially seen at larger inclinations, have higher \FWSIG ($\sim4\,\sigma$), suggesting the importance of the viewing angle as a driver in the \FWSIG distribution, although a contribution from \ER cannot be excluded.

    \item Exponential wings are not unique to LRDs. The Gaussian$\ast$Exponential profile is preferred in $\sim$20\% of our quasars (although the exact fraction depends on the continuum and NLR modelling), yet these sources lack the LRD hallmarks. Their near-UV and optical continua are bluer, their Balmer breaks are weaker, they show no Balmer absorption, and none of the three with X-ray coverage is X-ray weak. Exponential wings alone are therefore no proof of electron scattering in dense, LRD-like envelopes.

\end{itemize}

\noindent
We explored the physical drivers of the different line shapes in typical local quasars, demonstrating the shortcomings of simple analytical profiles. Long-term monitoring campaigns, such those initiated within the SDSS-V Black Hole Mapper programmes (\citealt{pallathadka_sdssv2025dr19}), will prove key to investigate the BLR evolution timescales of years while increasingly elaborate modelling efforts, incorporating its complex dynamics will be needed to analyse the upcoming stream of data on a population level.

\begin{acknowledgements}

BT, SC, SZ acknowledge support by European Union’s HE ERC Starting Grant No. 101040227 - WINGS. Views and opinions expressed are however those of the authors only and do not necessarily reflect those of the European Union or the European Research Council Executive Agency. Neither the European Union nor the granting authority can be held responsible for them. MS acknowledges support through the European Space Agency (ESA) Research Fellowship Programme in Space Science. RM,FDE, and XJ acknowledge support from the Science and Technology Facilities Council (STFC), by the European Research Council (ERC) through Advanced Grant 695671 ``QUENCH'', by the UK Research and Innovation (UKRI) Frontier Research grant RISEandFALL. RM also acknowledges support from a Royal Society Research Professorship grant.

\end{acknowledgements}

\bibliographystyle{aa} 
\bibliography{bibl}

\begin{appendix}

\section{Boundaries of the kinematical parameters for different models}
\label{app:kinematical_bounds}

Here, we describe the analytical forms of the line profiles, and their parameters used to perform the spectral fits.
\begin{itemize}
    \item Gaussian -- $G(\lambda; \lambda_{0},\sigma) = \frac{1}{\sqrt{2\pi} \sigma} e^{-\frac{(\lambda-\lambda_{0})^2}{2\sigma^2}}$

    \item double-Gaussian -- $G(\lambda; \lambda_{0}, F_1, \sigma_1, F_2, \sigma_2) = 
    \frac{F_1}{\sqrt{2\pi} \sigma_1} e^{-\frac{(\lambda-\lambda_{0})^2}{2\sigma_1^2}} + \frac{F_2}{\sqrt{2\pi} \sigma_2} e^{-\frac{(\lambda-\lambda_{0})^2}{2\sigma_2^2}}$

    \item Lorentzian -- $L(\lambda; \lambda_{0},\gamma) = \frac{2}{\pi} \frac{\gamma}{4 (\lambda - \lambda_{0})^2 + \gamma^2}$ where $\gamma$ is the FWHM of the profile

    \item Voigt -- $V(\lambda; \lambda_{0},\sigma,\gamma) = G(\lambda; \lambda_{0},\sigma) \ast L(\lambda; \lambda_{0},\gamma)$

    \item Gaussian $\ast$ Exponential -- For an exponential profile  $E(\lambda; \lambda_{0}, W)\sim e^{-\frac{|\lambda - \lambda_{0}|}{W}}$ the electron scattering profile is $GE(\lambda; \lambda_{0},\sigma,W,f_{scatt}) = f_{scatt}\, G(\lambda; \lambda_{0},\sigma) \ast E(\lambda; \lambda_{0},W) + (1 - f_{scatt}) \, G(\lambda; \lambda_{0}\,, \sigma)$
    
\end{itemize}

In Table~\ref{tbl:BLR_bounds} we report the boundary values adopted for the kinematical parameters of each line profile. These values were kept fixed across all runs. The minimum value for the broad component was set to a total FWHM of 800 \kms, while the maximum was set to 16000 \kms, which encompasses the whole \Hb FWHM distribution observed in the SDSS catalogue. In the case of composite profiles (Voigt, double-Gaussian, Gaussian$\ast$Exponential) we set the lower boundary for each component to the nominal SDSS resolution, that is $\sim$150 \kms. We clarify the reason using the Voigt profile as an example: if one broad component, suppose the Gaussian, becomes extremely narrow ($\lesssim$ 800 \kms), its contribution to the total width becomes negligible, and the profile is dominated by the Lorentzian component. If the Gaussian component within the Voigt profile hits a lower boundary, the model is ruled out of the competition for the best model. If this does not happen, the improvement on the bare Lorentzian model must be large enough to produce a significant $\Delta$BIC, otherwise this model is disfavoured, due to the larger number of parameters.

\begin{table}[h!]
\begin{center}
\begin{tabular}{c  c  c} 
 \hline
 Parameter & Min                  & Max                  \\ [0.5ex] 
           & $[\rm km \, s^{-1}]$ & $[\rm km \, s^{-1}]$ \\ [0.5ex] 
\hline
 Gaussian $\sigma$ & 340 & 6800 \\ 
 
 Lorentzian $\gamma$ & 800 & 16000 \\ 
 
 Voigt $\sigma$ & 65 & 6800 \\
 
 Voigt $\gamma$ & 150 & 16000 \\
 
 Double-Gaussian $\sigma_{1,2}$ & 65 & 6800 \\
 
 Gaussian$\ast$Exponential $\sigma$ & 65 & 6800 \\
 
 Gaussian$\ast$Exponential $W$ & 105 & 11540 \\
\hline
 
\end{tabular}
\caption{Here we report the minimum and maximum allowed values for the broad lines adopted in the fit.}
\label{tbl:BLR_bounds}
\end{center}
\end{table}

In Table~\ref{tbl:runs}, we summarise the main features of the different fitting runs.

\begin{table}[h!]
\centering
\setlength{\tabcolsep}{4pt}
\begin{tabular}{ccccc}
\hline
RUN & code & Continuum &  $v_{\rm NLR,out}$ & $\sigma_{\rm NLR,out}$\\
    &      &           & $[\rm km \, s^{-1}]$    & $[\rm km \, s^{-1}]$\\
\hline
RUN1 & mpfit & $f_{\lambda}\sim \big(\frac{\lambda}{\lambda_{i}}\big)^{\alpha_{i}}$ i=2 & $\pm$2000 & (65,1000)  \\
RUN2 & mpfit & $f_{\lambda}\sim \big(\frac{\lambda}{\lambda_{i}}\big)^{\alpha_{i}}$ i=1,3 & $\pm$2000 & (65,1250)  \\
RUN3 & mpfit & $f_{\lambda}\sim \big(\frac{\lambda}{\lambda_{i}}\big)^{\alpha_{i}}$ i=1,2,3 & $\pm$2000 & (65,1500) \\
RUN4 & lmfit & $f_{\lambda}\sim \mathcal{T}_{3}(\lambda) + \big(\frac{\lambda}{\lambda_{i}}\big)^{\alpha_{i}}$ i = 1 & $\pm$2000 & (65,1250) \\
\hline
\end{tabular}
\caption{Here $\lambda_{1}$=5100 \AA\, $\lambda_{2}$=5500 \AA\, and $\lambda_{3}$=6200 \AA\,, while $\mathcal{T}_{3}(\lambda)$ represents the third degree Chebyshev polynomial.}
\label{tbl:runs}
\end{table}

\section{Results of the different runs}
\label{app:runs}

\begin{figure}[h!]
\centering
\includegraphics[width=0.9\linewidth,clip]{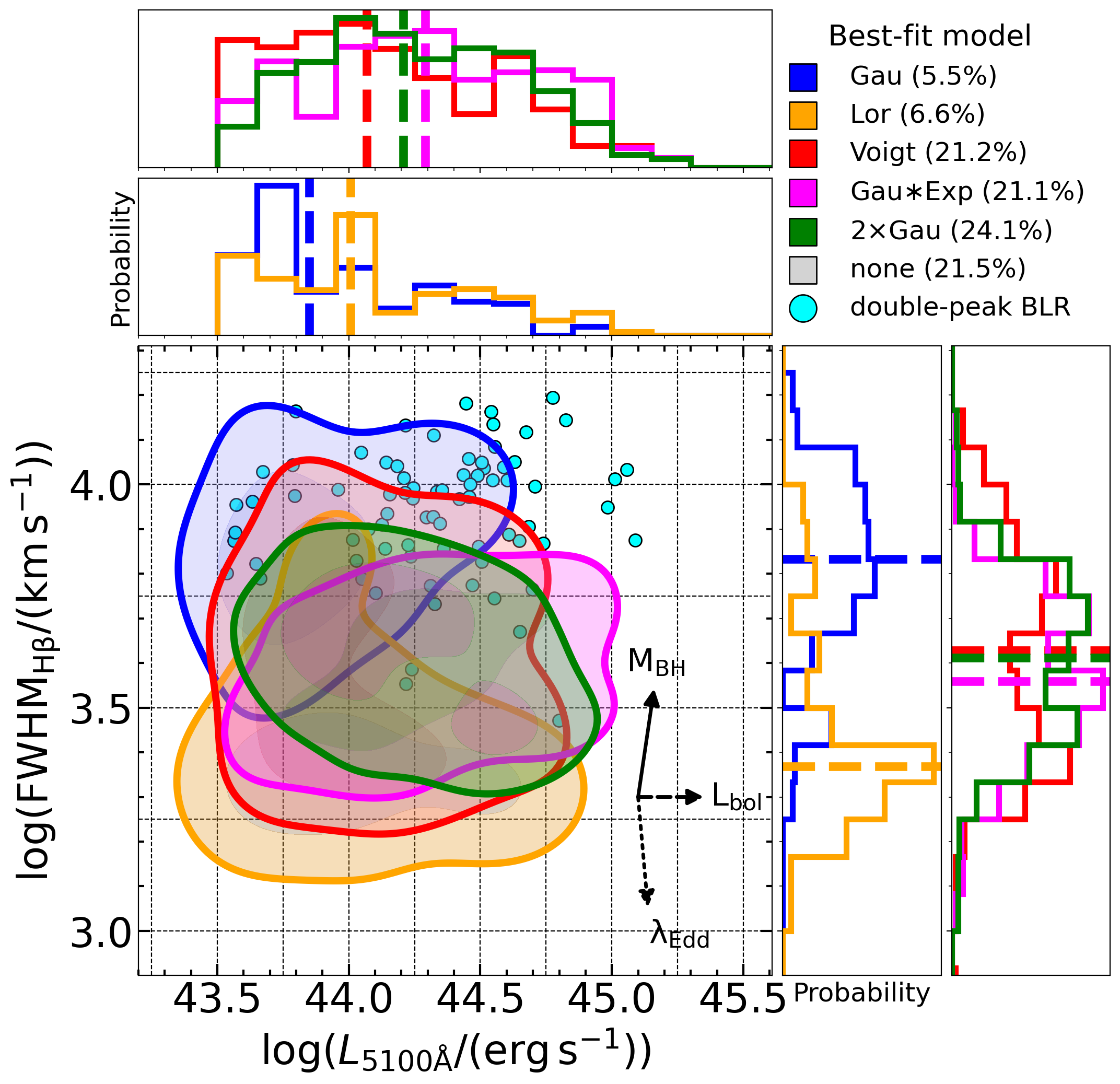}
\caption{Location in the parameter space of the different line profiles for RUN1.}
\label{fig:parspace_run1}
\end{figure}

\begin{figure}[h!]
\centering
\includegraphics[width=0.9\linewidth,clip]{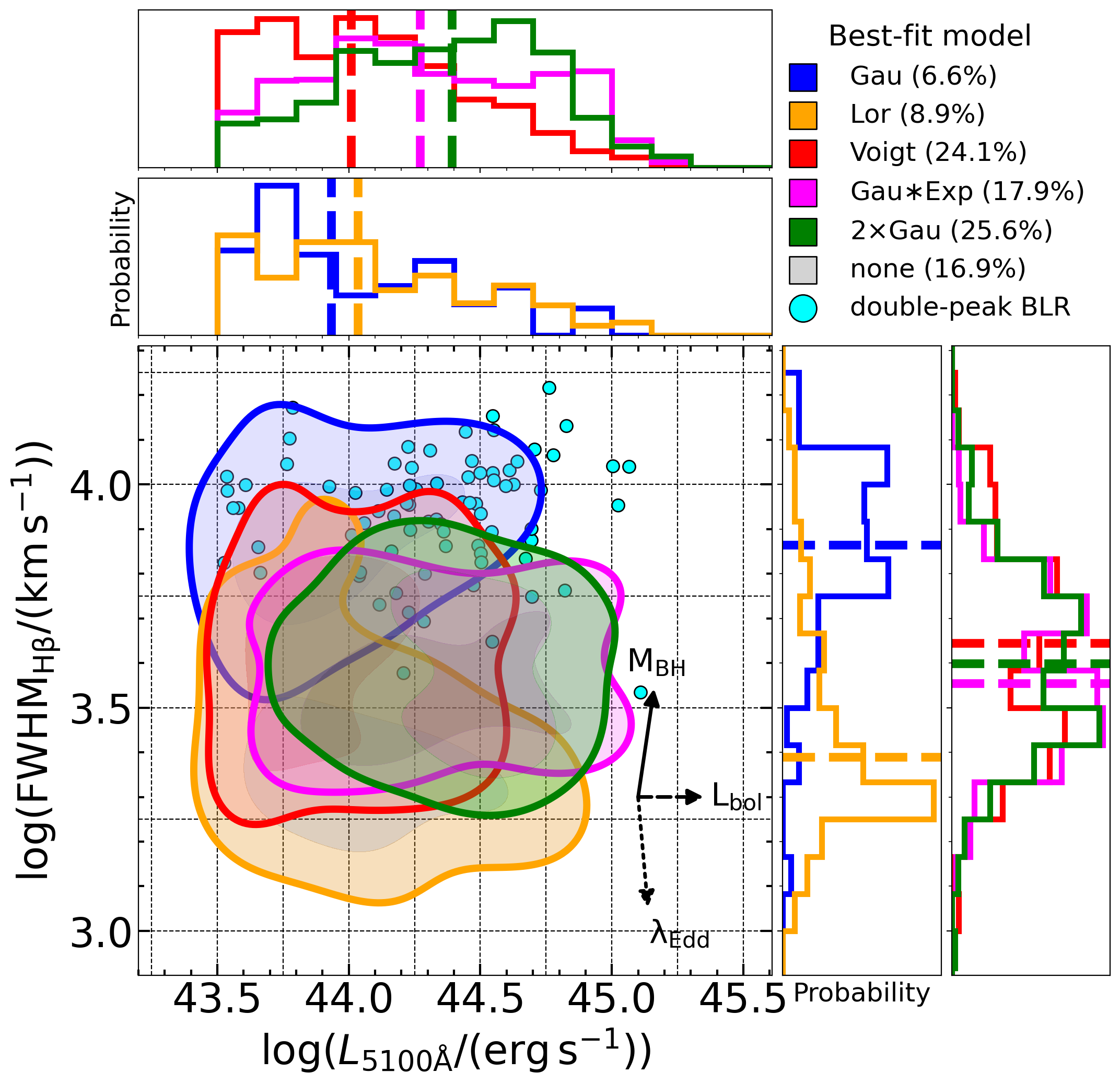}
\caption{Location in the parameter space of the different line profiles for RUN3.}
\label{fig:parspace_run3}
\end{figure}

\begin{figure}[h!]
\centering
\includegraphics[width=0.9\linewidth,clip]{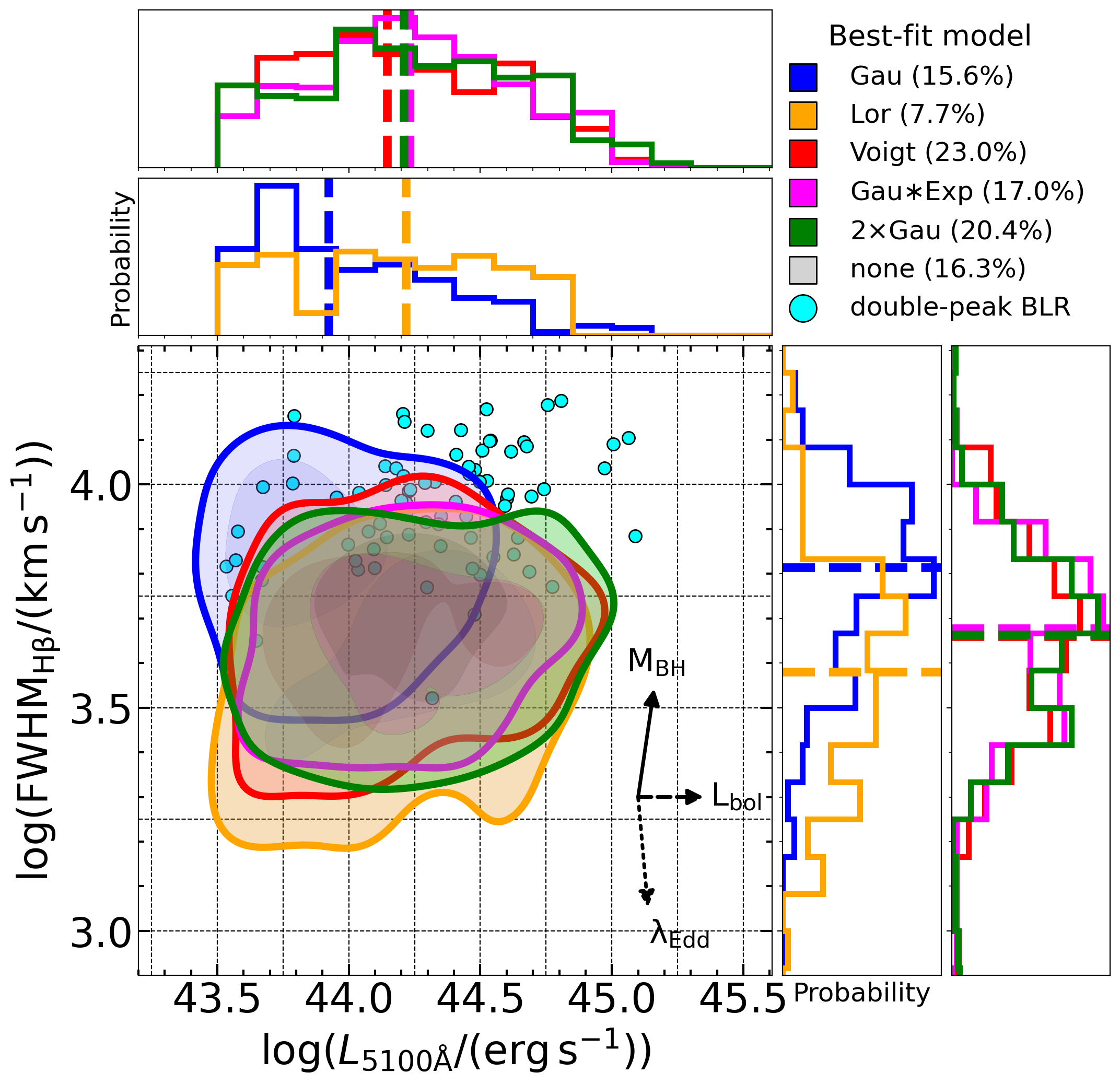}
\caption{Location in the parameter space of the different line profiles for different RUN4.}
\label{fig:parspace_run4}
\end{figure}

Here, in Fig.~\ref{fig:parspace_run1}, \ref{fig:parspace_run3} and \ref{fig:parspace_run4} we show the results of the different spectral fitting runs. We present results with our fiducial maximum \CHIdof=4 threshold. The results for RUN2 are shown in the main text. The incidence of each line profile varies significantly across the runs. For instance, the Gaussian ranges from $\simeq 6\%$ to $\simeq 16\%$. This aspect underscores the importance of the choice of the continuum and the boundaries set for the NLR kinematical parameters on the line best fit model. 
However the locus of each model in the parameter space does not change across the different runs, with the Gaussian and the Lorentzian profiles respectively at high and low \FWHM, while the other models overlap at intermediate \FWHM. Percentages might not sum up to 100\% because of rounding.



\section{Results of the different \CHIdof cuts}
\label{app:chi2dofmax}

\begin{figure}[h!]
\centering
\includegraphics[width=0.9\linewidth,clip]{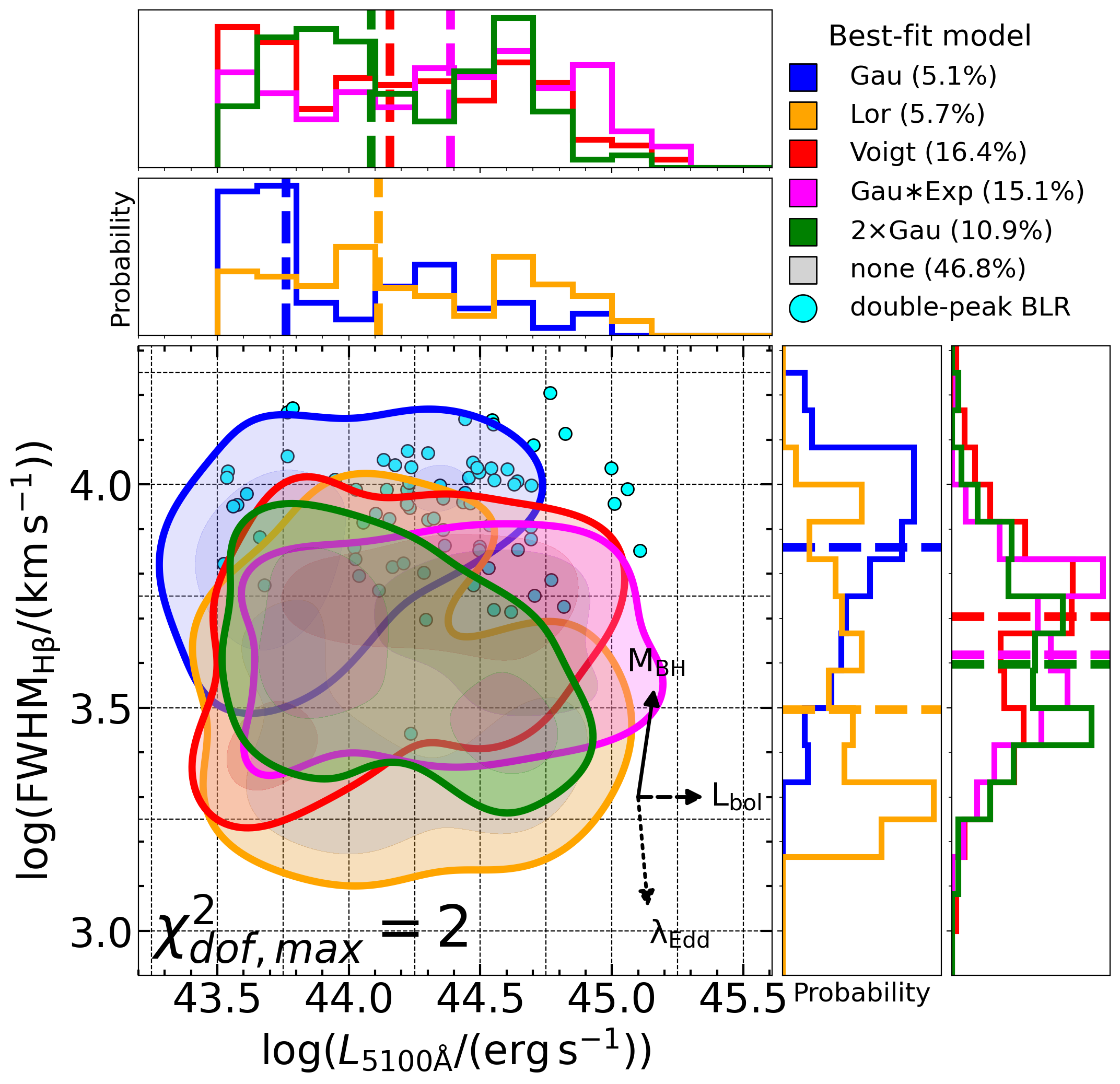}
\caption{Location in the parameter space of the different line profiles for different RUN2 applying a $\chi^2_{dof,max}=2$ cut.}
\label{fig:chi2dofmax2}
\end{figure}

\begin{figure}[h!]
\centering
\includegraphics[width=0.9\linewidth,clip]{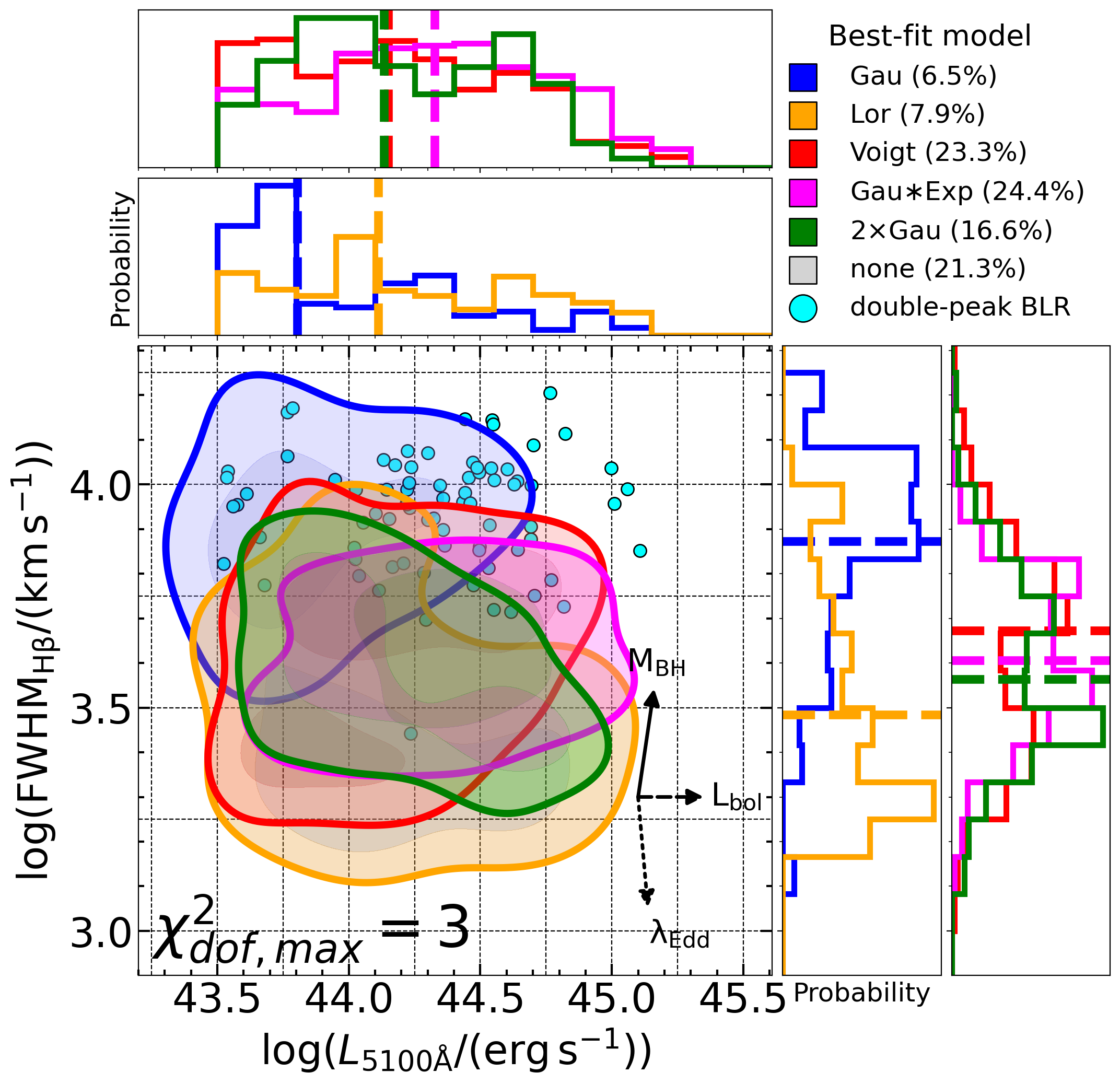}
\caption{Location in the parameter space of the different line profiles for different RUN2 applying a $\chi^2_{dof,max}=3$ cut.}
\label{fig:chi2dofmax3}
\end{figure}

\begin{figure}[h!]
\centering
\includegraphics[width=0.9\linewidth,clip]{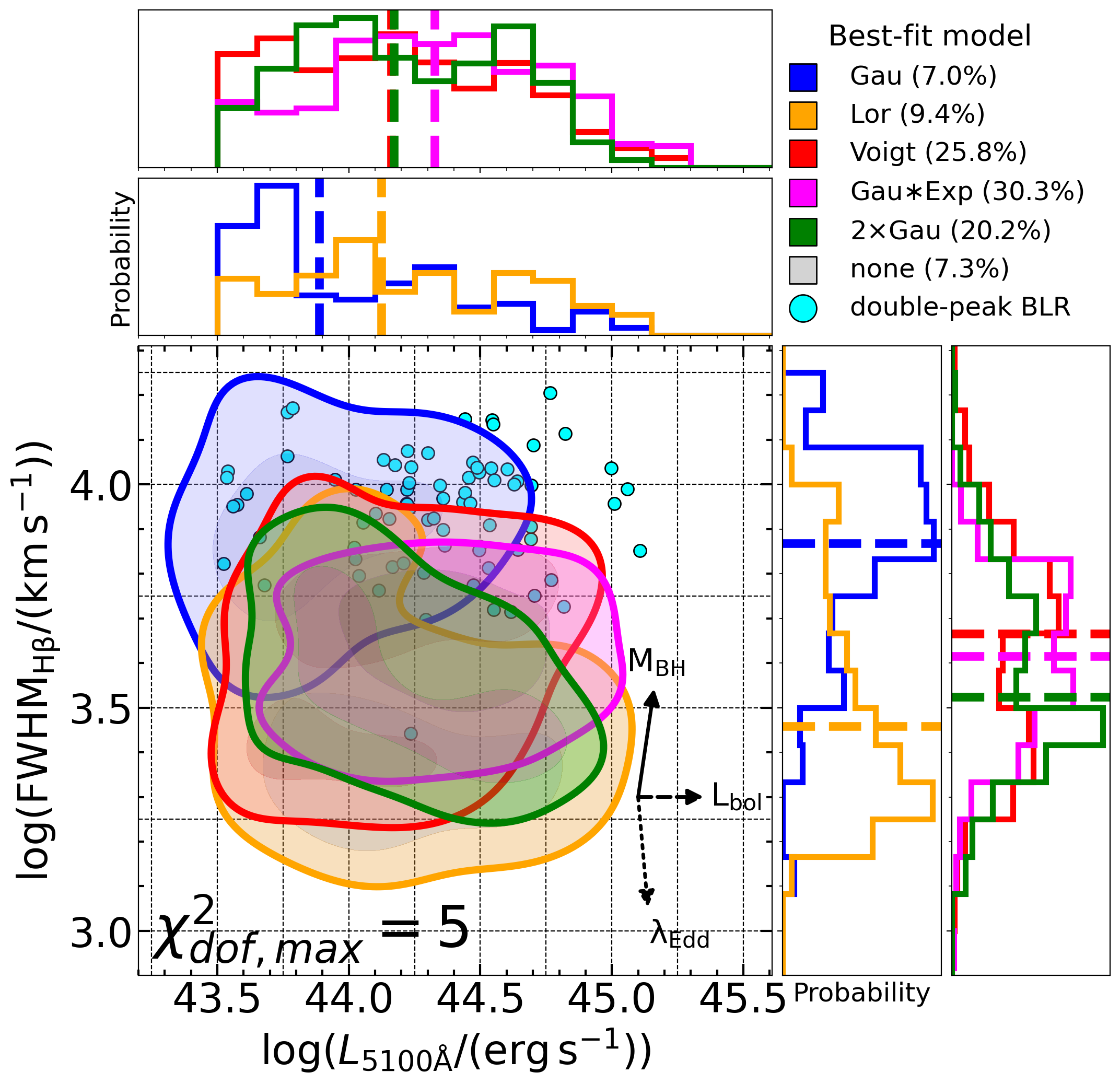}
\caption{Location in the parameter space of the different line profiles for different RUN2 applying a $\chi^2_{dof,max}=5$ cut.}
\label{fig:chi2dofmax5}
\end{figure}

Here, in Fig.~\ref{fig:chi2dofmax2}, \ref{fig:chi2dofmax3} and \ref{fig:chi2dofmax5} we highlight the effect of assuming different maximum acceptable \CHIdof ($\chi^2_{dof,max}$), respectively of $\chi^2_{dof,max}$=2, 3 and 5. The results for $\chi^2_{dof,max}$=4 are shown in the main text. We present the results for RUN 2, but we find no significant differences in the other runs. Note the increase of the fraction of sources where no model is found to be the best fit for lower values of $\chi^2_{dof,max}$. This results from our choice of rejecting models with $\chi^2_{dof}\geq \chi^2_{dof,max}$.


\section{Results using the pipeline uncertainty}
\label{app:no_unc_rescale}
\begin{figure}[h!]
\centering
\includegraphics[width=0.9\linewidth,clip]{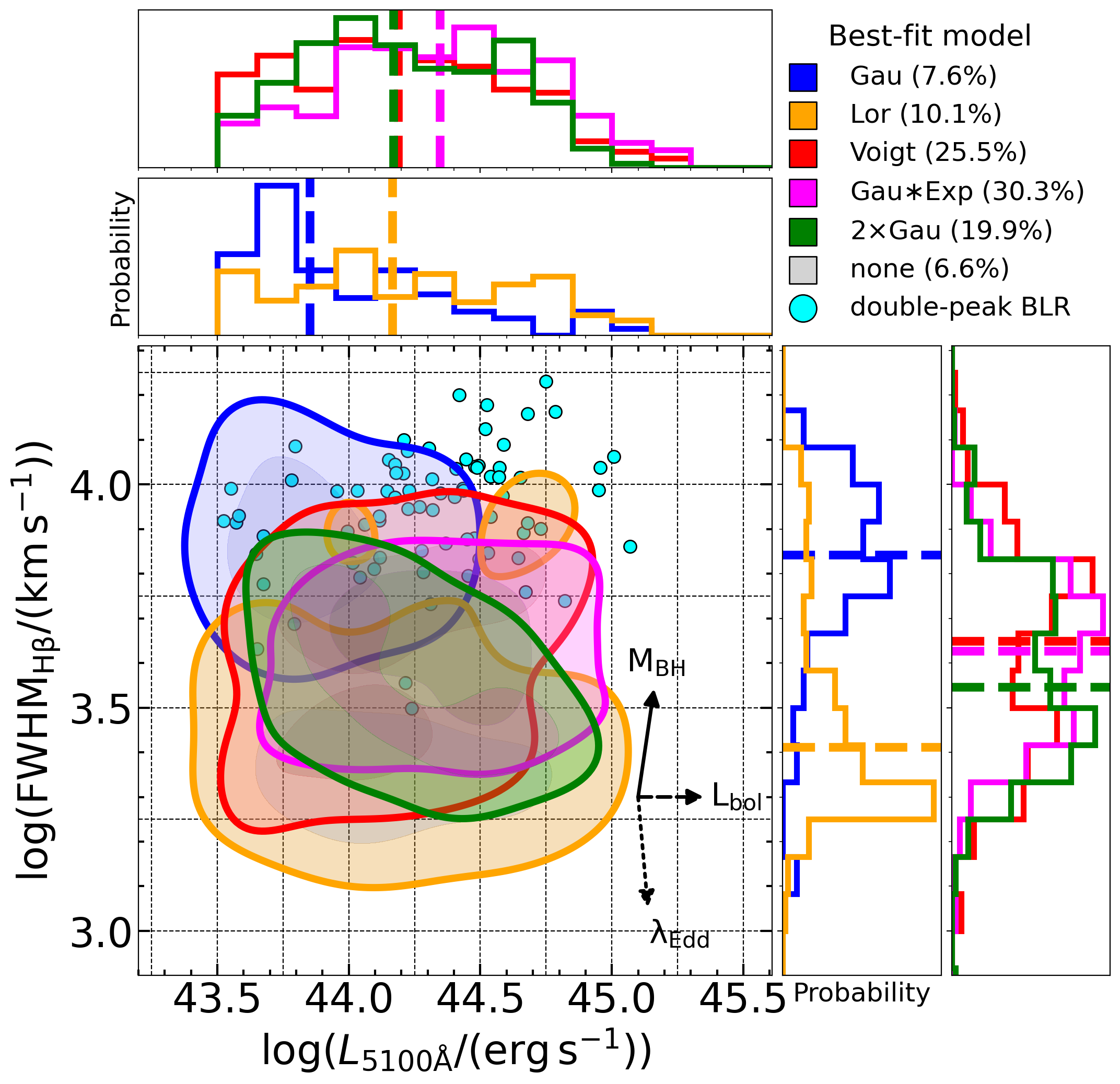}
\caption{Location in the parameter space of the different line profiles for different RUN2 without the `uncertainty regularisation' procedure applying a $\chi^2_{dof,max}=3$ cut.}
\label{fig:run2_no_unc_rescale}
\end{figure}

Here, in Fig.~\ref{fig:run2_no_unc_rescale} we show the parameter space with the loci of the best fit models for the sample analysed without applying the `uncertainty regularisation' procedure. The main trend remains unaltered. The main notable difference is that, being the pipeline uncertainties larger on average, the \CHIdof distribution shrinks towards smaller values. Therefore, here we employed a tighter quality cut by setting the maximum acceptable \CHIdof=3. 

\section{The $\rm FWHM/\sigma$ distribution of the high-EW[\ion{O}{iii}] sample}
\label{app:fwhm_sigma_highEWO3}

\begin{figure}[h!]
\centering
\includegraphics[width=\linewidth,clip]{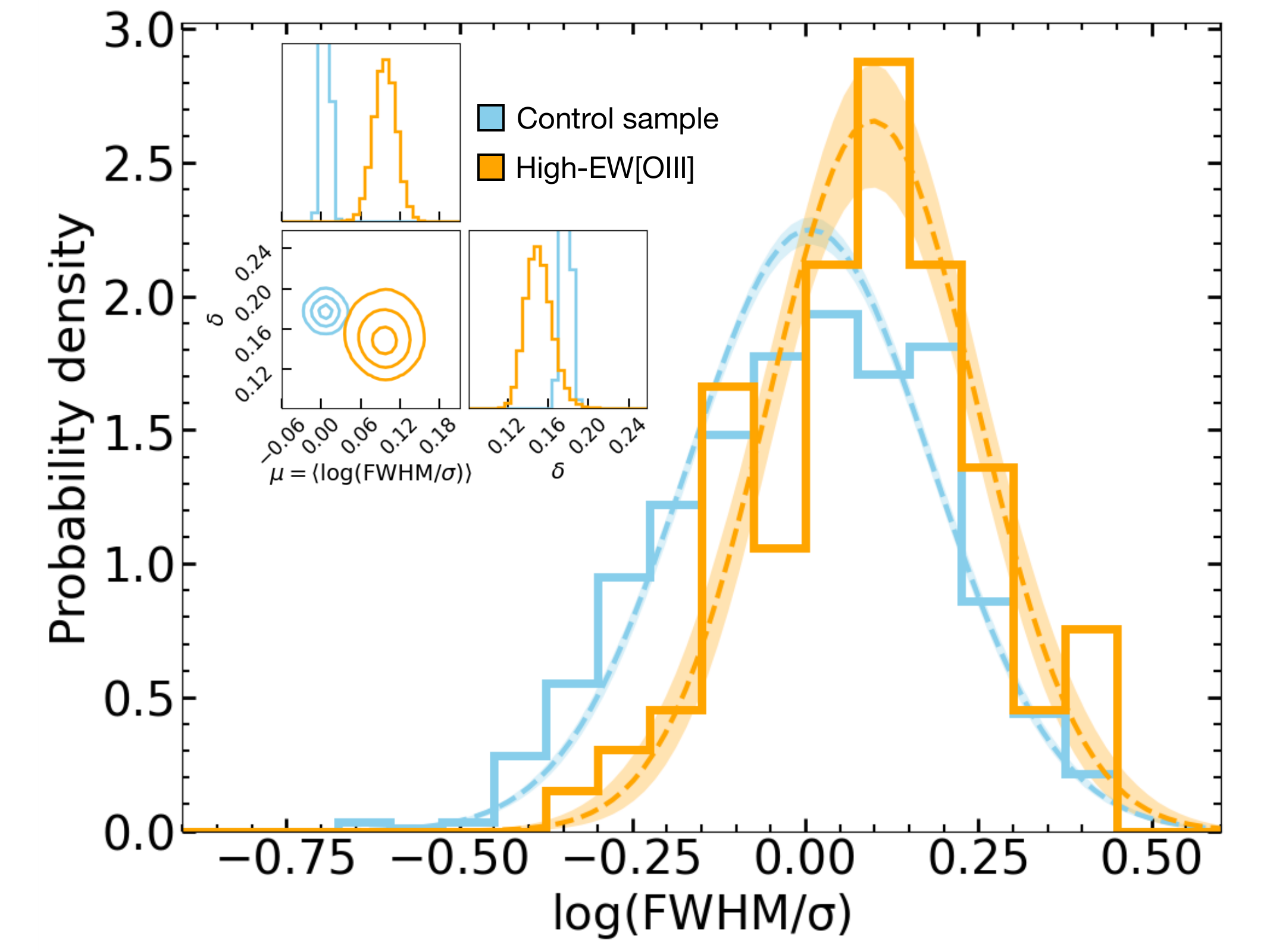}
\caption{Observed (solid) and intrinsic (dashed) \FWSIG distributions for the high-EW\oiii and the control sample. Shaded areas highlight the 16th–84th percentile range of the intrinsic distribution. The inset panel show the 1, 2 and 3 $\sigma$ contours of the posterior distributions for $\mu$ and $\delta$.}
\label{fig:fwhm_sigma_highEWO3}
\end{figure}

Here, in Fig.~\ref{fig:fwhm_sigma_highEWO3}, we show the distributions of \FWSIG for the high-EW\oiii and the control sample, described in \ref{sec:o3_inclination}. The inset panel shows the posterior distributions for $\mu$ and $\delta$ resulting from the log-normal fit of the two \FWSIG distributions.

\end{appendix}

\end{document}